\documentclass[a4paper,fleqn]{cas-dc}

\usepackage[authoryear]{natbib}

\begin{document}
\let\WriteBookmarks\relax
\def\floatpagepagefraction{1}
\def\textpagefraction{.001}

\shorttitle{Thermodynamic history and CNO isotopes in classical novae}
\shortauthors{A. Alnaqbi et~al.}

\title[mode = title]{Thermodynamic-history sensitivity of single-zone CNO processing under nova-like conditions}

%% TODO: add co-authors, e-mail addresses and ORCID identifiers before
%% submission.  The list below carries the first author only.
\author[1]{Alshaima J. Alnaqbi}
%\cormark[1]
\credit{Investigation, Writing -- original draft}

\affiliation[1]{organization={Department of Applied Physics and Astronomy,
                              University of Sharjah},
                city={Sharjah},
                country={United Arab Emirates}}

\author[2]{Mohammed H. Talafha}
\cormark[1]
\credit{Conceptualization, Methodology, Investigation, Writing -- original draft}

\affiliation[2]{organization={Research Institute of Sciences and Engineering, University of Sharjah},
                city={Sharjah},
                country={United Arab Emirates}}

\author[1,3]{Mashhoor A. Al-Wardat}
\credit{Investigation, Writing -- original draft}

\affiliation[3]{organization={Sharjah Space and Astronomy Hub, University of Sharjah},
                city={Sharjah},
                country={United Arab Emirates}}                

\cortext[cor2]{Corresponding author}

\begin{abstract}
Nova nucleosynthesis depends on both the nuclear reaction network and the thermodynamic evolution of the accreted envelope. We quantify the latter with single-zone calculations using \textsc{NucNetPy}, JINA ReacLib rates and a solar initial composition. Holding all nuclear and numerical inputs fixed, we compare an idealised exponential expansion with a synthetic S1-like trajectory of the ONe nova model S1. The grouped CNO ratio $R_{15/14}$ rises from $3.68\times10^{-3}$ to $0.460$ in the exponential model and to $1.958$ along the trajectory, enhancement factors of $125$ and $533$. The high-temperature exposure dominates, contributing a factor of $3.66$; the temperature and density terms are order-dependent and nearly cancel, and a residual $1.22$ lies outside the exponential family altogether. The six principal hot-CNO links hold a common flow to within a factor of two for $37\ \mathrm{s}$, but $^{15}\mathrm{O}$ is dominated by side feeding through $^{18}\mathrm{F}(\mathrm{p},\alpha)^{15}\mathrm{O}$ until the $^{16}\mathrm{O}$ sustaining it is exhausted, so the loop approaches steady flow only after the temperature maximum. Increasing the network from $68$ to $370$ nuclides changes the final ratio by about $0.16\,\%$. Elemental abundances are more sensitive: the trajectory depletes oxygen by $\sim4.8\times10^{2}$, whereas the exponential model leaves it slightly enhanced. $R_{15/14}$ is therefore a robust local diagnostic of CNO processing.
\end{abstract}

\begin{highlights}
\item Side feeding through $^{18}\mathrm{F}(\mathrm{p},\alpha)^{15}\mathrm{O}$
      delays steady flow.
\item The S1-like trajectory enhances $R_{15/14}$ by $533$ versus $125$.
\item High-temperature exposure dominates the matched-control response.
\item $R_{15/14}$ changes by only $0.16\,\%$ between $68$ and $370$ nuclides.
\item Oxygen is depleted by $\sim4.8\times10^{2}$, far less network-converged.
\end{highlights}


\maketitle

\section{Introduction}
\label{sec:intro}

Classical novae occur in close binaries in which hydrogen-rich material is accreted onto a white dwarf. As the accreted envelope is compressed and heated, thermonuclear burning ignites under degenerate conditions and runs away, driving the temperature up on a timescale short compared with the envelope's ability to expand \citep{Starrfield2016}. Hydrogen burns mainly through the CNO cycles. At the temperatures reached in the outburst, the proton-capture rates on the CNO nuclei become faster than the competing beta decays, and the cycle changes character. In the cold cycle the flow proceeds as
\begin{equation}
\begin{split}
  ^{12}\mathrm{C}(\mathrm{p},\gamma)\,^{13}\mathrm{N}(\beta^+\nu)\,
  ^{13}\mathrm{C}(\mathrm{p},\gamma)\,^{14}\mathrm{N}(\mathrm{p},\gamma)\, \\
  ^{15}\mathrm{O}(\beta^+\nu)\,^{15}\mathrm{N}(\mathrm{p},\alpha)\,
  ^{12}\mathrm{C}
\end{split}
  \label{eq:cold_cycle}
\end{equation}
its rate is limited by the slowest proton capture, $^{14}\mathrm{N}(\mathrm{p},\gamma)^{15}\mathrm{O}$. In the hot cycle $^{13}\mathrm{N}$ captures a proton before it can decay, so the flow follows 
\begin{equation}
\begin{split}
  ^{12}\mathrm{C}(\mathrm{p},\gamma)\,^{13}\mathrm{N}(\mathrm{p},\gamma)\,
  ^{14}\mathrm{O}(\beta^+\nu)\,^{14}\mathrm{N}(\mathrm{p},\gamma)\, \\
  ^{15}\mathrm{O}(\beta^+\nu)\,^{15}\mathrm{N}(\mathrm{p},\alpha)\,^{12}\mathrm{C}
\end{split}
  \label{eq:closed_cycle}
\end{equation}
in which $^{13}\mathrm{N}(\mathrm{p},\gamma)^{14}\mathrm{O}$ replaces the decay of $^{13}\mathrm{N}$. Material then accumulates on $^{14}\mathrm{O}$ and $^{15}\mathrm{O}$, whose beta decays are temperature independent, and these two nuclei act as waiting points that set the circulation time of the cycle \citep{RolfsRodney1988,Adelberger2011}. At the highest temperatures reached here a third waiting point, $^{18}\mathrm{Ne}$, joins them through the CNO-II/III path, as Section~\ref{subsec:steady_flow} shows. The isotopes $^{14}\mathrm{N}$, $^{15}\mathrm{N}$, $^{14}\mathrm{O}$ and $^{15}\mathrm{O}$ are therefore the natural tracers of that flow and of the freeze-out that ends it.

Detailed nova models have established that the nucleosynthetic outcome depends strongly on the white dwarf composition and on the peak thermodynamic conditions \citep{JoseHernanz1998}, and systematic studies of reaction-rate uncertainties have identified which individual rates carry that dependence \citep{Iliadis2002,Downen2013}. Rate evaluations and their uncertainties have improved substantially over the same period \citep{Iliadis2001,Iliadis2010,Sallaska2013}. What has received less systematic attention is the shape of the temperature--density history itself: how much of the outcome is fixed by the peak temperature, and how much by the time the material spends near it. Single-zone post-processing is well suited to that question, because the thermodynamic history is an input that can be varied cleanly while everything else is held fixed \citep{Denissenkov2014}. We have previously used single-zone networks of this kind, built on \textsc{NucNet Tools} \citep{NucNetTools}, to follow the evolution of light-element abundances through the successive burning phases of the Sun \citep{Talafha2018} and to study neon isotopes \citep{Alkhajeh2026}. Those calculations followed a quiescent, slowly evolving history; the present work applies the same single-zone approach to the opposite regime, in which the thermodynamic conditions change on a timescale comparable with the nuclear one.

In this work we perform dynamic single-zone reaction-network calculations of nova hydrogen burning under two thermodynamic prescriptions, an idealised exponential expansion and an analytically constructed, nova-like temperature--density history anchored to the peak temperature of a published ONe nova model, and follow the diagnostic ratio
\begin{equation}
  \label{eq:ratio}
  R_{15/14} =
  \frac{Y(^{15}\mathrm{N}) + Y(^{15}\mathrm{O})}
       {Y(^{14}\mathrm{N}) + Y(^{14}\mathrm{O})} ,
\end{equation}
which traces the redistribution of material between the $A = 14$ and $A = 15$ CNO isotopes. We ask four questions. How different are the two histories in their final $R_{15/14}$? Which reactions and which timescales set that difference? Does the answer survive enlarging the network beyond the CNO region? And is the isotopic ratio in fact the most sensitive observable available, or does the elemental composition constrain the conditions more tightly?

\section{Computational method}
\label{sec:method}

\subsection{Reaction network and solver}
\label{subsec:solver}

The nucleosynthesis calculations were performed with \textsc{NucNetPy} \citep{nucnetpy}, a pure-Python reaction-network package released under an open licence. It is a reimplementation, rather than a wrapper, of the approach taken by the C/C++ \textsc{NucNet Tools} \citep{NucNetTools}, from which it inherits its data model and its input formats. Our earlier abundance studies \citep{Talafha2016,Talafha2018,Alkhajeh2026} were carried out with \textsc{NucNet Tools} itself; the present work is the first published application of \textsc{NucNetPy}. It reads nuclear data in the formats of the Joint Institute for Nuclear Astrophysics (JINA) ReacLib library \citep{Cyburt2010} and of libnucnet, calculates temperature-dependent reaction rates and nuclear flows, and integrates the resulting abundance equations. For the present work, the burning material is represented by a single homogeneous zone whose temperature and density are prescribed functions of time. The calculations are therefore carried out in post-processing mode, in which the nuclear abundances respond to the imposed thermodynamic evolution, while the corresponding nuclear energy generation does not modify the temperature or density profiles.

The composition is described by the molar abundances
$Y_i=X_i/A_i$, where $X_i$ and $A_i$ are the mass fraction and mass number of isotope $i$, respectively. Their evolution is determined from
\begin{equation}
  \label{eq:ydot}
  \frac{\mathrm{d}Y_i}{\mathrm{d}t}
  =
  \sum_j N_{ij} r_j ,
\end{equation}
where $r_j$ is the flow associated with reaction $j$, and $N_{ij}$ gives the net number of nuclei of species $i$ produced or destroyed by that reaction. This formulation allows all production and destruction channels to be included in the same system of ordinary differential equations.

For a two-body proton-capture reaction $i(\mathrm{p},\gamma)k$, the corresponding flow is
\begin{equation}
  \label{eq:flow}
  F_{i(\mathrm{p},\gamma)k}
  =
  \rho N_A \langle \sigma v \rangle_i
  Y_i Y_{\mathrm{p}},
\end{equation}
where $\rho$ is the density, $N_A\langle\sigma v\rangle_i$ is the thermally averaged reaction rate, and $Y_{\mathrm{p}}$ is the proton abundance. For a one-body beta decay, the flow is $F_{\beta,i}=\lambda_iY_i$, where $\lambda_i$ is the decay constant. The reaction flows are recalculated during the integration using the instantaneous values of temperature, density and composition.

The abundance equations form a stiff system because the nuclear timescales involved in nova hydrogen burning cover many orders of magnitude. At the highest temperatures, some proton-capture reactions proceed on timescales much shorter than one second, whereas the beta decays of unstable CNO nuclei and the cooling tail can extend over tens or hundreds of seconds. An explicit integration scheme would therefore require prohibitively small time-steps, determined by the fastest reaction in the network.

We solve the abundance equations with the backward differentiation formula implemented in SciPy \citep{Virtanen2020}, using the \textsc{NucNetPy} \texttt{evolve\_zone} interface. The analytic Jacobian of the reaction network is supplied to the solver. This improves the convergence of the implicit iterations and avoids the repeated numerical evaluation of abundance derivatives by finite differences, which becomes particularly expensive during the rapid temperature rise.

The integrations use a relative tolerance of $10^{-8}$ and an absolute tolerance of $10^{-25}$. The relative tolerance was gradually reduced until the final value of the diagnostic ratio $R_{15/14}$ remained unchanged in its sixth significant figure. The adopted absolute tolerance is sufficiently small for the isotopes that contribute to the present analysis, whose relevant abundances remain above approximately $10^{-12}$. Reducing it further to values near $10^{-30}$ leads to much smaller internal time-steps during the runaway, without producing a measurable change in the final abundances. The numerical convergence and mass-conservation tests are discussed in Appendix~\ref{app:verification}.

\subsection{Nuclear data and network construction}
\label{subsec:network}

Both the nuclide data and the reaction data used in the present calculations are taken from the JINA ReacLib library \citep{Cyburt2010}, using the \texttt{20180319default2} snapshot: the set of nuclides carried by each network is those the library knows about within the charge and neutron-excess limits given below, and their reaction rates are the library's own. The library represents each reaction rate by a set of seven-parameter exponential fits that can be evaluated over the temperature range relevant to stellar nucleosynthesis. Both forward and reverse reactions are included when they are available in the library. The nuclide and rate records were extracted and processed with \texttt{pynucastro} \citep{Smith2023pynucastro}, which redistributes the library; the nuclear mass excesses were taken from the atomic mass evaluation \citep{Wang2021} rather than from the library's own mass table. Every network archive records both provenances, so the origin of each quantity can be checked against the stored data.

The adopted nuclear network has to be sufficiently large to include all reaction paths that can influence the CNO isotopes, yet small enough to permit repeated integrations for different thermodynamic histories and numerical tests. We have therefore constructed three networks from the same reaction-rate library. They include nuclei with charge numbers $Z\leq10$, $Z\leq20$, and $Z\leq30$, respectively. In each case, the nuclear chart is additionally restricted by the condition
\begin{equation}
  N-Z \leq 3+\frac{Z}{4},
  \label{eq:neutron_cut}
\end{equation}
where $N$ and $Z$ are the neutron and proton numbers. This condition removes nuclei located far from the region relevant to nova hydrogen burning, while allowing the permitted neutron excess to increase with nuclear charge.

A charge-independent neutron-richness cut is not suitable for the larger networks because the valley of stability moves progressively towards larger $N-Z$ with increasing mass. Such a cut would, for example, exclude stable nuclei such as $^{36}\mathrm{S}$, $^{44}\mathrm{Ca}$ and $^{56}\mathrm{Fe}$, although they are present in the adopted initial composition. The charge-dependent condition in Eq.~\eqref{eq:neutron_cut} provides a simple compromise that retains the stable and moderately proton-rich nuclei relevant to the calculations without extending the network unnecessarily towards the neutron-rich side.

The resulting small, intermediate and large networks contain, respectively, $68$, $201$, and $370$ nuclides, coupled by $535$, $2119$, and $4172$ reactions. The smallest network contains the complete CNO region together with the light-particle reactions needed to connect it. The two larger networks extend the calculation through the Ne--Na and Mg--Al regions and towards the Si--Ca and iron-group nuclei. Their main purpose in the present work is to determine whether leakage from the CNO cycles can alter the diagnostic abundance ratio. The comparison between the three networks is presented in Section~\ref{sec:results}.

Before the integrations were carried out, the raw reaction library was examined for entries that would lead to unphysical accumulation of material or unnecessary numerical stiffness. Three types of entries required special treatment.

\begin{enumerate}[(i)]

\item {Particle-unbound nuclei without an explicit destruction channel.}
The reaction library contains channels that produce nuclei such as $^{5}\mathrm{Li}$, $^{8}\mathrm{Be}$ and $^{9}\mathrm{B}$, although these nuclei are particle unbound and decay almost immediately. If they are retained without a corresponding break-up reaction, they behave as artificial end points of the network and gradually accumulate material. Reactions producing these species were therefore rewritten so that their physical break-up products are produced directly. This treatment is analogous to representing the decay of $^{8}\mathrm{B}$ by its final light-particle products rather than by a short-lived intermediate state.

\item {Prompt particle emitters.}
Some unstable nuclei are assigned one-body decay rates that are many orders of magnitude faster than all other processes in the network. For example, the channel
$^{18}\mathrm{Na}\rightarrow\mathrm{p}+{}^{17}\mathrm{Ne}$ has a rate of approximately $5\times10^{20}\ \mathrm{s}^{-1}$. Explicitly retaining such a nucleus adds an extremely short numerical timescale, although its abundance is never physically significant. Nuclei with one-body rates greater than $10^{12}\ \mathrm{s}^{-1}$ were identified automatically and eliminated by replacing their production channels with reactions leading directly to their decay products.

\item {Low-temperature extrapolation of the rate fits.}
The ReacLib parameterisation is not intended to be extrapolated indefinitely towards zero temperature. Below approximately $T_9=0.01$, some fitted neutron-induced rates increase unphysically and may introduce large numerical flows during the late cooling phase. We therefore impose a lower temperature limit of $T_9=0.01$ when evaluating the nuclear rates. This modification does not affect the nova nucleosynthesis considered here because charged-particle reactions have already become negligible at this temperature as a result of the Coulomb barrier. The beta decays that remain active during the cooling tail are independent of this temperature floor.

\end{enumerate}

Electron screening corrections are not included in the present calculations. The thermodynamic histories considered here remain below $T_9\simeq0.45$ and $\rho\simeq2.2\times10^{4}\ \mathrm{g\,cm^{-3}}$, for which the plasma is only weakly coupled. Under these conditions, screening is expected to yield corrections smaller than those from the other modelling uncertainties considered in this work. Its omission is therefore not expected to alter the comparison between the two prescribed thermodynamic histories.

\subsection{Initial composition}
\label{subsec:composition}

For the present calculations, we adopt the solar elemental composition of \citet{bergemann2025chemical}. The elemental abundances are distributed among the individual nuclides using the corresponding solar isotopic ratios, after which the mass fractions are converted to molar abundances through $Y_i=X_i/A_i$. The same initial composition is used for all thermodynamic histories and network sizes so that differences between the calculations can be attributed to the imposed temperature--density evolution or to the extent of the nuclear network.

Of particular importance for the present study are the initial abundances of the nitrogen isotopes that enter the diagnostic ratio defined in Eq.~\eqref{eq:ratio}. Their adopted mass fractions are $X(^{14}\mathrm{N}) = 7.97\times10^{-4}, X(^{15}\mathrm{N}) = 3.14\times10^{-6}$. After conversion to molar abundances, these values give $R_{15/14}^{\mathrm{init}}=  3.68\times10^{-3}$. This value is used as the reference against which the enhancement factors obtained from the nova calculations are measured.

Deuterium is not included in the initial composition. Hydrogen-rich material transferred from the companion star is expected to have destroyed its primordial deuterium before the onset of the nova outburst. Retaining a solar deuterium abundance in the single-zone calculation produces a short and artificial enhancement of the energy-generation rate during the first microsecond, owing to the rapid burning of deuterium. This transient has no measurable effect on the later CNO evolution or on the final value of $R_{15/14}$, and deuterium is therefore set to zero in all the calculations.

The three networks described in Section~\ref{subsec:network} do not contain the same set of nuclides. In particular, the smaller networks cannot accommodate the fraction of the solar composition assigned to nuclei lying outside their adopted charge range. These species are removed from the initial abundance vector, and the remaining mass fractions are then normalised so that
\begin{equation}
  \sum_i X_i = 1.
\end{equation}
The excluded mass fraction is $0.32\,\%$ for the network with $Z\leq10$ and $0.13\,\%$ for the network with $Z\leq20$, whereas no material is removed from the $Z\leq30$ network. This normalisation multiplies all retained abundances by the same constant factor. It therefore does not alter abundance ratios formed from nuclides present in the same network, including $R_{15/14}$. The small differences in the excluded mass fraction between the three networks consequently have no direct effect on the diagnostic ratio used in the present analysis.

\subsection{Thermodynamic histories}
\label{subsec:thermo}

The single-zone calculations require the temperature and density to be specified as functions of time. In \textsc{NucNetPy}, these quantities are supplied to the \texttt{evolve\_zone} routine through a thermodynamic function that returns the instantaneous values of $T_9$ and $\rho$. The reaction rates and nuclear flows are then recalculated at each stage of the integration using the current temperature, density and composition. As the calculations are performed in post-processing mode, the nuclear energy generation does not alter the imposed thermodynamic evolution.

For the present work, we consider two thermodynamic prescriptions. The first is an idealised exponential expansion, while the second represents a zone in a nova outburst whose peak temperature is that of model S1 of \citet{Iliadis2002} and described in detail below. The use of the same nuclear network, initial composition and numerical method in both cases allows the effect of the thermodynamic history to be examined separately. The {exponential model} is defined by
\begin{equation}
  \rho(t)
  =
  \rho_0
  \exp\left(-\frac{t}{\tau}\right),
  \qquad
  T_9(t)
  =
  T_{9,0}
  \exp\left(-\frac{t}{3\tau}\right)
  \label{eq:exp_thermo}
\end{equation}
where $\tau$ is the expansion time-scale. This prescription gives $T_9\propto\rho^{1/3}$, with the density decreasing on the time-scale $\tau$ and the temperature on the longer time-scale $3\tau$. The reference calculation adopts $T_{9,0}=0.20$,  $ \rho_0=1.5\times10^{4}\ \mathrm{g\,cm^{-3}},$$ \tau=0.20\ \mathrm{s}, $ and is followed to $t=100\ \mathrm{s}$. Unlike a complete nova trajectory, this model begins at its maximum temperature and density and describes only the subsequent expansion and cooling. 

To examine the sensitivity of the nucleosynthesis to the expansion rate, additional calculations were carried out for $\tau = 0.05,\ 0.10,\ 0.20,\ 0.50,\ \text{and}\ 1.00\ \mathrm{s}.$ All other input quantities were kept unchanged. This sequence spans a factor of twenty in expansion time-scale and provides a controlled test of the time available for proton captures before the material cools.

The {trajectory model} uses a temperature--density history constructed to represent a nova zone whose peak temperature is that of model S1 of \citet{Iliadis2002}, an ONe white dwarf of $1.35\ M_\odot$ accreting with $50\%$ core--envelope mixing, for which the published maximum temperature is $T_{9,\max}=0.418$.

It is important to be explicit about what this history is. Only the peak temperature and the identity of the model are taken from \citet{Iliadis2002}; that work does not tabulate the time series. The shape of the profile is an analytic construction, and we give it here in full.  Writing $t_{\max}=100\ \mathrm{s}$ for the time of the temperature maximum, the heating branch $0\leq t\leq t_{\max}$ uses the normalised logistic
\begin{equation}
  s(t)=\frac{L(t)-L(0)}{L(t_{\max})-L(0)}
  \label{eq:logistic}
\end{equation}
where
\begin{equation}
  L(t)=\left[1+\exp\left\{-k\left(\frac{t}{t_{\max}}-u_0\right)\right\}\right]^{-1}
  \label{eq:l}
\end{equation}
with midpoint $u_0=0.86$ and steepness $k=16$, so that
\begin{equation}
  T_9(t)=T_{9,0}+\left(T_{9,\max}-T_{9,0}\right)s(t),
  \label{eq:heating_t}
\end{equation}
\begin{equation}
  \ln\rho(t)=\ln\rho_0+\left(\ln\rho_{\max T}-\ln\rho_0\right)s(t)
  \label{eq:heating_rho}
\end{equation}
For $t>t_{\max}$ the cooling and expansion are stretched exponentials,
\begin{equation}
  T_9(t)=T_{9,\mathrm{floor}}+\left(T_{9,\max}-T_{9,\mathrm{floor}}\right)
  \exp\left[-\left(\frac{t-t_{\max}}{25\ \mathrm{s}}\right)^{1.25}\right]
  \label{eq:cooling_t}
\end{equation}
\begin{equation}
  \rho(t)=\rho_{\max T}
  \exp\left[-\left(\frac{t-t_{\max}}{45\ \mathrm{s}}\right)^{0.90}\right]
  \label{eq:cooling_rho}
\end{equation}
with $T_{9,0}=0.070$, $T_{9,\max}=0.418$, $T_{9,\mathrm{floor}}=0.010$, $\rho_0=2.20\times10^{4}$ and $\rho_{\max T}=4.00\times10^{3}\ \mathrm{g\,cm^{-3}}$. The density of Eq.~\eqref{eq:cooling_rho} is additionally held at a construction lower bound of $10^{-12}\ \mathrm{g\,cm^{-3}}$, which takes effect only beyond $t\simeq2.5\times10^{3}\ \mathrm{s}$, long after the composition has frozen; it is a property of the profile, not of the rate evaluation discussed below. Evaluated on the tabulated times, Eqs.~\eqref{eq:logistic}--\eqref{eq:cooling_rho} reproduce the stored profile to within $5\times10^{-9}$ in temperature and $7\times10^{-8}$ in density, the residual being the precision to which the file is written. 

We refer to this history below as a synthetic S1-like benchmark. None of the results reported here should be read as a property of a hydrodynamic nova calculation, nor as a result of \citet{Iliadis2002} beyond the peak temperature itself. The label ``S1-like'' refers only to the adopted peak temperature and the ONe model classification. Our network calculations use the solar initial composition defined in Section~\ref{subsec:composition}, rather than the $50\,\%$ mixture of solar-accreted material and ONe white-dwarf core material adopted for the original S1 hydrodynamic calculation. The present results therefore isolate the effects of the adopted thermodynamic history at fixed solar composition and should not be interpreted as nucleosynthetic predictions for model S1 itself.

%Both thermodynamic histories in this study are consequently analytic. The comparison is between a simple exponential cooling and expansion prescription and a richer parameterisation that adds a heating phase, a broad maximum and separate cooling laws for temperature and density. That comparison is well posed, and it is what the matched controls of Section~\ref{subsec:matched_controls} are designed to decompose, but it does not by itself establish what a multi-zone calculation would give.

For the present calculation, the S1-like values of temperature and density are interpolated linearly in time as the abundance integration proceeds; this is the interpolation performed by the trajectory object that is handed to the solver, and both temperature and density are treated the same way. Interpolating the density linearly rather than in $\ln\rho$ is immaterial here: through the burning episode the density changes by less than $0.4\,\%$ between consecutive rows, and the two schemes differ by less than $10^{-5}$ of the density. They differ by up to $1\,\%$ only beyond $t\simeq400\ \mathrm{s}$, by which time the composition has long since frozen. In contrast to the exponential prescription, this trajectory includes an initial heating phase, the thermonuclear runaway and the subsequent expansion and cooling. The trajectory begins at $T_9=0.070$, $\rho=2.200\times10^{4}\ \mathrm{g\,cm^{-3}}$. The temperature reaches its maximum value, $T_{9,\max}=0.418$, at $t=100.0\ \mathrm{s}$. At this time, the density has already decreased to $4.000\times10^{3}\ \mathrm{g\,cm^{-3}}$. The density therefore declines while the temperature is still rising, so that the two are not related by a simple exponential law during the runaway.

The high-temperature part of the trajectory is relatively broad. The synthetic trajectory remains above $T_9=0.2$ for approximately $38.4\ \mathrm{s}$ and above $T_9=0.1$ for approximately $64.2\ \mathrm{s}$. These durations are obtained by sampling the interpolated history on a fine uniform grid and summing the intervals above the threshold, which is also how the exposure of each matched control in Section~\ref{subsec:matched_controls} is measured, so that every model in this paper is treated identically. This prolonged exposure to high temperature distinguishes the trajectory calculation from the exponential model, in which cooling begins immediately at $t=0$. The last S1-like point occurs at $t=3.00\times10^{3}\ \mathrm{s}$, where $T_9=1.0\times10^{-2}$, $\rho=1.0\times10^{-12}\ \mathrm{g\,cm^{-3}}$.
For the evaluation of the reaction rates, temperatures below $T_9=0.01$ are replaced by the lower limit introduced in Section~\ref{subsec:network}. For this profile, that replacement never takes effect. The analytic function of Eq.~\eqref{eq:cooling_t} approaches $T_9=0.01$ asymptotically and never crosses it; in the tabulated file, whose values are stored to finite precision, the temperature first rounds to $0.01000000$ at $t\simeq406\ \mathrm{s}$. No S1-like temperature lies below the adopted rate-evaluation floor. Two distinct lower bounds on the density should be kept apart. The bound of $10^{-12}\ \mathrm{g\,cm^{-3}}$ quoted in Eq.~\eqref{eq:cooling_rho} belongs to the construction of the profile itself and becomes active after $t\simeq2.5\times10^{3}\ \mathrm{s}$, long after the nuclear composition has frozen, so it does not affect the reported nucleosynthesis. The separate floor imposed here for the evaluation of the rates is $10^{-30}\ \mathrm{g\,cm^{-3}}$, eighteen orders of magnitude below the lowest density, and is never reached at all. By the time the temperature is near the limit, the charged-particle reactions have become negligible. The later evolution is controlled mainly by the decays of the remaining unstable nuclei. The integration is terminated at the final point. We do not extend the calculation beyond this time by holding the last temperature and density fixed, because this would represent an extrapolation of the thermodynamic history. The nuclear composition has, in any case, frozen well before the end of the trajectory.

\begin{figure}
  \centering
  \includegraphics[width=\columnwidth]
  {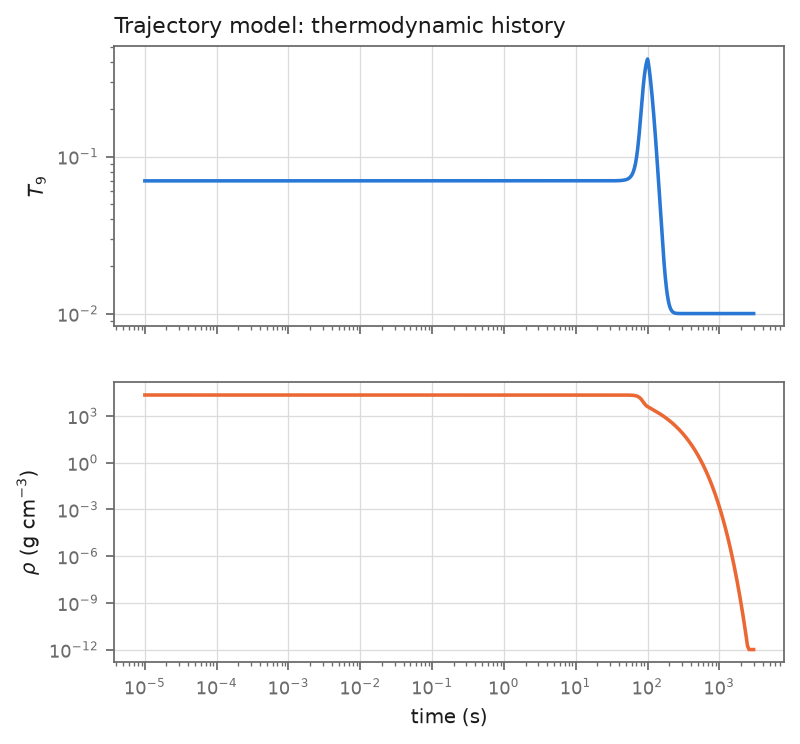}
  \caption{Temperature and density of the synthetic S1-like trajectory used for the single-zone calculation, anchored to the peak temperature of model S1 of \citet{Iliadis2002}. The temperature reaches a maximum of $T_9=0.418$ at $t=100.0\ \mathrm{s}$ and subsequently decreases as the material expands.}
  \label{fig:traj_thermo}
\end{figure}

Figure~\ref{fig:traj_thermo} shows the temperature and density evolution of the S1-like model. The main differences between the two adopted prescriptions are therefore not limited to their peak temperatures. They also include the heating phase, the duration of the high-temperature interval and the relation between temperature and density during the expansion.

\subsection{Nuclear-flow and time-scale diagnostics}
\label{subsec:diagnostics}

To identify the nuclear processes responsible for the final abundance distributions, we calculate a set of reaction-flow and time-scale diagnostics along each thermodynamic history. These quantities are evaluated at the stored output times using the same temperature, density and composition as in the abundance integration. They are used only for the subsequent analysis and do not modify the imposed thermodynamic evolution.

For each reaction $j$, \textsc{NucNetPy} evaluates the nuclear flow $F_j$ from the instantaneous reaction rate and reactant abundances. The resulting flows provide a direct measure of the rate at which material is transferred through the different branches of the network. In the present work, particular attention is given to the principal reactions of the hot CNO cycles, including the proton-capture reactions and the beta decays connecting $^{12}\mathrm{C}$, $^{13}\mathrm{N}$, $^{14}\mathrm{O}$, $^{14}\mathrm{N}$, $^{15}\mathrm{O}$ and $^{15}\mathrm{N}$.

For a proton-capture reaction on nuclide $i$, the corresponding destruction time-scale is defined as
\begin{equation}
  \tau_{\mathrm{p}\gamma,i}
  =
  \frac{Y_i}{F_{i(\mathrm{p},\gamma)}}
  =
  \left[
    \rho N_A\langle\sigma v\rangle_iY_{\mathrm{p}}
  \right]^{-1}.
  \label{eq:pg_timescale}
\end{equation}
For a beta-unstable nuclide, the decay time-scale is
\begin{equation}
  \tau_{\beta,i}
  =
  \lambda_i^{-1}.
  \label{eq:beta_timescale}
\end{equation}
A comparison of these quantities shows whether the evolution of a given nuclide is controlled primarily by proton capture, beta decay or the changing thermodynamic conditions. The characteristic temperature and density time-scales are calculated from the imposed thermodynamic history as
\begin{equation}
  \tau_T
  =
  \left|
    \frac{T_9}{\mathrm{d}T_9/\mathrm{d}t}
  \right|,
  \qquad
  \tau_\rho
  =
  \left|
    \frac{\rho}{\mathrm{d}\rho/\mathrm{d}t}
  \right|.
  \label{eq:thermo_timescales}
\end{equation}
These time-scales measure how rapidly the physical conditions change compared with the nuclear processing. Proton captures remain effective while their nuclear time-scales are shorter than, or comparable to, the thermodynamic time-scale. They cease to alter the composition once the material cools sufficiently that $\tau_{\mathrm{p}\gamma}$ becomes much longer than $\tau_T$.

The derivatives in Eq.~\eqref{eq:thermo_timescales} are obtained numerically from the same thermodynamic function that is supplied to the solver, evaluated at the output times. For the synthetic S1-like trajectory, that function returns values interpolated linearly between the rows of the profile. No smoothing is applied at any stage, either to the tabulated data or to the derivatives. Differentiating a piecewise-linear interpolant requires care about the two grid spacings involved. Across the burning episode, the profile is tabulated at intervals of $0.050\ \mathrm{s}$, and the output spacing is $0.042\ \mathrm{s}$, so consecutive output points can fall within a single table interval, over which the interpolant has constant slope. The resulting $\mathrm{d}T_9/\mathrm{d}t$ is therefore mildly stepped on the $0.05\ \mathrm{s}$ scale, and $\tau_T$ should not be read at the resolution of one output point. This does not affect the use made of it here, which is a comparison against nuclear time-scales on the cooling branch, over tens of seconds. The derivatives themselves are second-order central differences on the non-uniform output grid, reducing to second-order one-sided differences at its two ends.

Two limitations of $\tau_T$ should be stated. First, it diverges wherever $\mathrm{d}T_9/\mathrm{d}t$ vanishes, which happens at the temperature maximum and at the minor stationary points of the profile; near these times $\tau_T$ is large and varies rapidly, and no physical meaning attaches to its value. It is not regularised, and in the figures it is drawn with an upper cut-off. Second, and consequently, the comparison between nuclear and thermodynamic time-scales is used only on the cooling branch, where $\mathrm{d}T_9/\mathrm{d}t$ is large and $\tau_T$ is well determined. That is also the only place where the comparison is needed, since freeze-out occurs there.

For the diagnostic ratio defined in Eq.~\eqref{eq:ratio}, the freeze-out time is determined directly from its numerical evolution. We define $t_{\mathrm{fo}}$ as the earliest time after which
\begin{equation}
  \frac{
    \left|
      R_{15/14}(t_{\mathrm{final}})
      -
      R_{15/14}(t)
    \right|
  }{
    R_{15/14}(t_{\mathrm{final}})
  }
  < 0.01
  \label{eq:freezeout}
\end{equation}
remains satisfied at all later output times. This definition does not assume that freeze-out occurs at a particular temperature or density. It identifies the point at which the subsequent evolution changes the final ratio by $< 1\%$.

This numerical definition and the time-scale comparison introduced above are distinct criteria, and neither is derived from the other. Equation~\eqref{eq:freezeout} measures when the diagnostic ratio stops changing; the time-scale crossing identifies when the reactions that could still change it can no longer keep pace with the cooling. The crossing is therefore used here as a physical interpretation of the numerically determined freeze-out time, and its consistency is checked in Section~\ref{subsec:history_comparison} rather than assumed.

We also examine whether the hot CNO cycle approaches steady flow, Eq.~(\ref{eq:closed_cycle}). For this purpose, the flow of every link of the closed cycle is normalised to that of the reaction $^{14}\mathrm{N}(\mathrm{p},\gamma)^{15}\mathrm{O}$,
\begin{equation}
  Q_j
  =
  \frac{F_j}{
    F_{^{14}\mathrm{N}(\mathrm{p},\gamma)^{15}\mathrm{O}}
  }
  \label{eq:flow_ratio}
\end{equation}
In a steady-flow sequence, the flows through consecutive reactions are approximately equal and the corresponding values of $Q_j$ approach unity. Departures from unity therefore indicate the accumulation or depletion of material at particular nuclei and identify the reactions that limit the circulation of material through the cycle. The reaction $^{14}\mathrm{N}(\mathrm{p},\gamma)^{15}\mathrm{O}$ is adopted here as the reference flow because it is the limiting step of the cold cycle; whether it retains that role at the temperatures reached along the trajectory is examined in Section~\ref{subsec:steady_flow} rather than assumed.

Equal flows around a loop are necessary for steady flow but not sufficient, because a nuclide can also be fed or drained by reactions that do not belong to the loop at all. We therefore test each intermediate separately. For nuclide $i$, let $F_{\mathrm{pd}}$ be the flows of the two links of Eq.~\eqref{eq:closed_cycle} that produce and destroy it, and let $F_{\mathrm{side}}$ be the flows of every other reaction in the network that has $i$ as a reactant or a product. The side-flow fraction is
\begin{equation}
  f_{\mathrm{side},i}
  =
  \frac{\sum \left| F_{\mathrm{side},i} \right|}{
    \sum \left| F_{\mathrm{pd},i} \right| + \sum \left| F_{\mathrm{side},i} \right|
  }.
  \label{eq:side_flow}
\end{equation}
The sums run over the full network, not over a selected subset of channels, and they are evaluated from the stored abundances of all $68$ species. A value of $f_{\mathrm{side},i}$ well below unity means that nuclide $i$ is fed and drained by the cycle alone, so that the agreement of the surrounding flows can be read as circulation. A value approaching unity means the opposite: most of the material passing through that nuclide never travels around the loop, and equal loop flows there carry no information about steady flow.

Finally, the specific nuclear energy-generation rate is evaluated along each calculation from the instantaneous nuclear reaction flows. It is used to locate the period of strongest nuclear burning and to compare it with the evolution of the abundances and reaction time-scales. Because the calculations are performed in post-processing mode, this energy-generation rate is a diagnostic quantity and is not coupled back to the temperature or density history.

\section{Results}
\label{sec:results}

\subsection{Comparison of the two thermodynamic histories}
\label{subsec:history_comparison}

The principal results obtained with the exponential and tabulated thermodynamic histories are summarised in Table~\ref{tbl:comparison}. Both calculations use the $Z\leq10$ network, the same solar initial composition and the same numerical settings. The differences between them therefore arise from the imposed temperature--density evolution. The enhancement factor is defined as $f_{\mathrm{enh}}=  R^{\mathrm{final}}_{15/14}/R^{\mathrm{init}}_{15/14}$.

\begin{table}[width=.9\linewidth,cols=6,pos=h]
\caption{Results of the single-zone calculations for the exponential and tabulated thermodynamic histories. Both calculations use the $Z\leq10$ network.}
\label{tbl:comparison}
\begin{tabular*}{\tblwidth}{@{} LLLLLL@{} }
\toprule
Model &
$R^{\mathrm{init}}_{15/14}$ &
$R^{\mathrm{final}}_{15/14}$ &
$f_{\mathrm{enh}}$ &
$t_{\mathrm{fo}}$ (s) &
$T_{9,\max}$ \\
\midrule
Exponential &
$3.68\times10^{-3}$ &
$0.460$ &
$125$ &
$0.23$ &
$0.200$ \\
Trajectory &
$3.68\times10^{-3}$ &
$1.958$ &
$533$ &
$144.5$ &
$0.418$ \\
\bottomrule
\end{tabular*}
\end{table}

\begin{figure}
  \centering
  \includegraphics[width=\columnwidth]
  {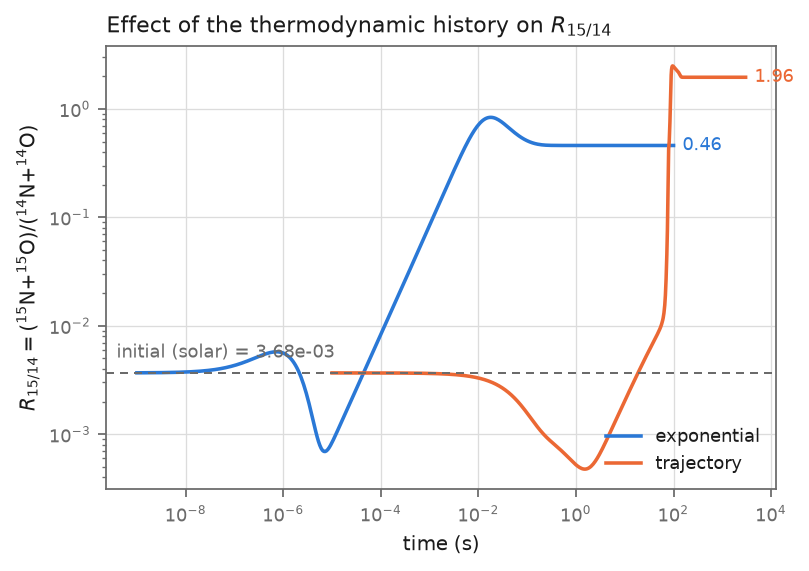}
  \caption{Evolution of $R_{15/14}$ for the exponential model and the synthetic S1-like trajectory. The ratio initially decreases as the solar $^{15}\mathrm{N}$ is destroyed, subsequently rises as the hot CNO reactions become active, and finally approaches its frozen value.}
  \label{fig:ratio}
\end{figure}

Figure~\ref{fig:ratio} compares the evolution of $R_{15/14}$ for the two histories. In the exponential model, the ratio reaches a final value of $0.460$, corresponding to an enhancement by a factor of $125$ relative to the initial solar value. For the synthetic S1-like trajectory, the final ratio is $1.958$, or $533$ times its initial value. The two final values therefore differ by a factor of approximately $4.26$.

The evolution of the ratio has the same general form in both calculations. It first decreases from its solar value, subsequently rises above it and reaches a maximum before settling to its final value. The maximum values are $0.836$ for the exponential model and $2.491$ for the synthetic S1-like trajectory. The ratio therefore temporarily exceeds its final value in both cases, although the magnitude and duration of this overshoot depend strongly on the thermodynamic history.

The initial decrease is caused by the rapid destruction of the $^{15}\mathrm{N}$ present in the solar composition. At the beginning of the calculations, the reactions $^{18}\mathrm{O}(\mathrm{p},\alpha)^{15}\mathrm{N}$ and $^{15}\mathrm{N}(\mathrm{p},\alpha)^{12}\mathrm{C}$ carry some of the largest flows in the network. The latter removes $^{15}\mathrm{N}$ faster than it can initially be replenished, causing $R_{15/14}$ to fall by more than one order of magnitude. These reactions also make an important contribution to the initial nuclear energy-generation rate. Its value differs considerably between the two calculations because they start from different temperatures: it is $3.5\times10^{18}\ \mathrm{erg\,g^{-1}\,s^{-1}}$ in the exponential model, which begins at its maximum temperature of $T_9=0.20$, and $1.0\times10^{15}\ \mathrm{erg\,g^{-1}\,s^{-1}}$ along the synthetic S1-like trajectory, which begins at $T_9=0.070$.

\begin{figure}
  \centering
  \includegraphics[width=\columnwidth]
  {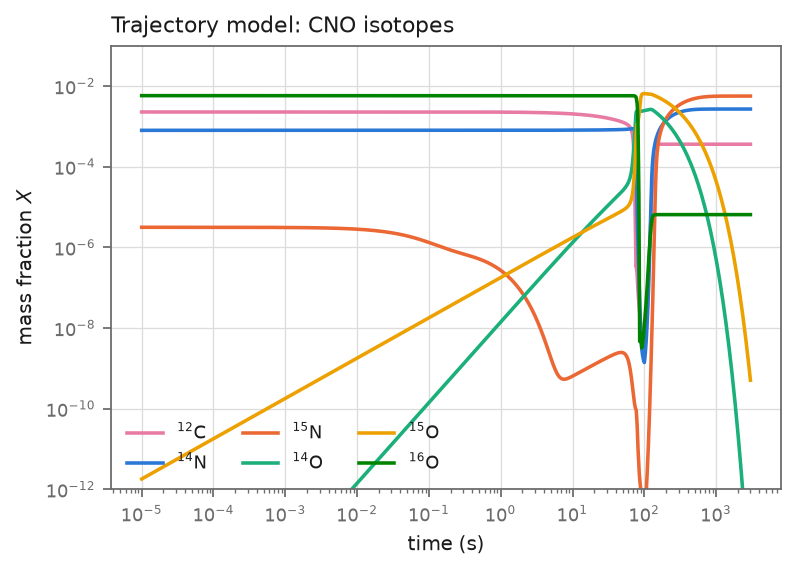}
  \caption{Mass fractions of the principal CNO isotopes along the synthetic S1-like trajectory. The unstable nuclei $^{14}\mathrm{O}$ and $^{15}\mathrm{O}$ accumulate during the high-temperature phase and decay after the proton-capture flows have declined. The $^{16}\mathrm{O}$ abundance is strongly reduced during the burning episode.}
  \label{fig:abund}
\end{figure}

\begin{figure}
  \centering
  \includegraphics[width=\columnwidth]
  {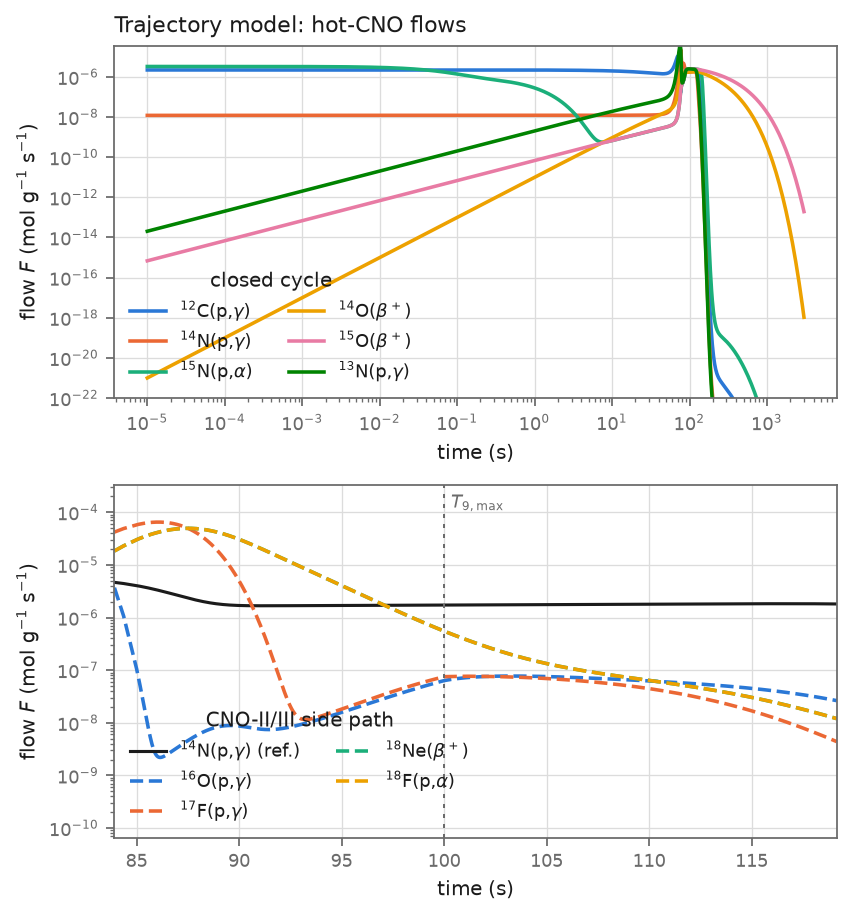}
  \caption{Reaction flows along the synthetic S1-like trajectory. Upper panel: the six links of the closed cycle of Eq.~\eqref{eq:closed_cycle}. Lower panel: the CNO-II/III side path of Eq.~\eqref{eq:cno_iii}, dashed, against the flow of $^{14}\mathrm{N}(\mathrm{p},\gamma)^{15}\mathrm{O}$ in solid black; it is linear in time and restricted to the hot phase, where the logarithmic axis above would compress the burning episode into a single spike. The $^{18}\mathrm{Ne}(\beta^+)$ curve lies hidden beneath $^{18}\mathrm{F}(\mathrm{p},\alpha)$, the two agreeing to within $0.1\%$. $^{18}\mathrm{F}(\mathrm{p},\alpha)^{15}\mathrm{O}$ exceeds the reference flow from $t=83.9$ to $97.1\ \mathrm{s}$, peaking at $21$ times it, and falls below it again before the temperature maximum, which is dotted. This is the side feeding of $^{15}\mathrm{O}$ quantified in Section~\ref{subsec:steady_flow}.}
  \label{fig:flows}
\end{figure}

As the temperature increases, or while it remains sufficiently high, material is processed through the hot CNO cycles. The reaction $^{12}\mathrm{C}(\mathrm{p},\gamma)^{13}\mathrm{N}$ feeds the cycle, and the subsequent proton captures and beta decays populate $^{14}\mathrm{O}$ and $^{15}\mathrm{O}$. Their evolution in the trajectory calculation is shown in Fig.~\ref{fig:abund}, while the corresponding reaction flows are presented in Fig.~\ref{fig:flows}. The accumulation of the $A=15$ nuclei relative to those with $A=14$ causes the diagnostic ratio to rise above its initial value.

The different freeze-out times reflect the different rates at which the two models cool. For the exponential model, $\tau_T=3\tau=0.6\ \mathrm{s}$, and the proton-capture time-scales increase rapidly as the temperature falls. The ratio becomes stable to within $1\%$ of its final value at $t_{\mathrm{fo}}=0.23\ \mathrm{s}$. For the synthetic S1-like trajectory, the temperature first rises towards the thermonuclear maximum and then decreases on a substantially longer time-scale. Nuclear processing consequently continues until $t_{\mathrm{fo}}=144.5\ \mathrm{s}$.

\begin{figure}
  \centering
  \includegraphics[width=\columnwidth]
  {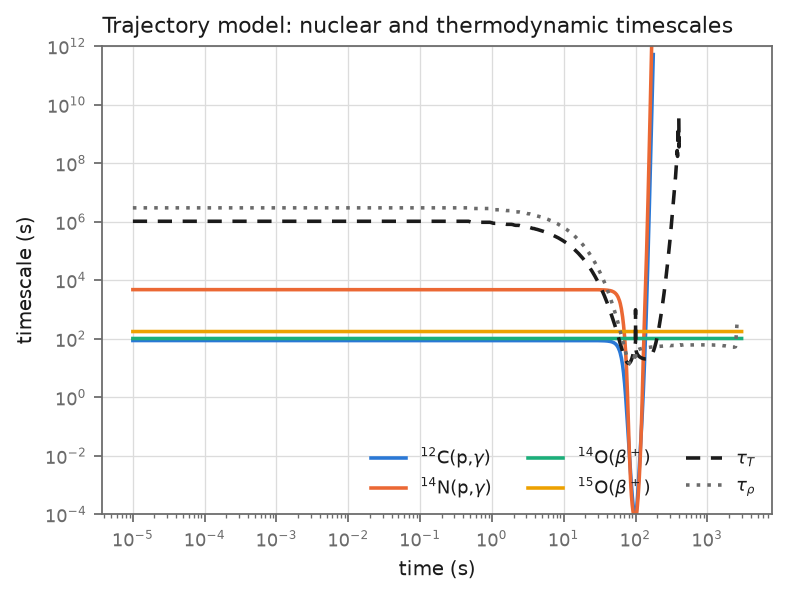}
  \caption{Nuclear and thermodynamic time-scales along the synthetic S1-like trajectory. The proton-capture time-scales cross the thermodynamic time-scale $\tau_T$ over the interval surrounding the numerically determined freeze-out time, providing a physical interpretation of the cessation of charged-particle processing.}
  \label{fig:timescales}
\end{figure}

Figure~\ref{fig:timescales} shows the comparison between the nuclear and thermodynamic time-scales for the S1-like trajectory model. The time-scale crossing is consistent with, and provides a physical interpretation of, the numerically determined freeze-out time, but it does not reproduce it as a single number, because the reactions that can still alter the ratio do not cease together. Along the cooling branch of the trajectory, $^{14}\mathrm{N}(\mathrm{p},\gamma)^{15}\mathrm{O}$, which transfers material from the $A=14$ to the $A=15$ group, becomes slower than $\tau_T$ at $t=128.1\ \mathrm{s}$ ($T_9=0.138$); $^{12}\mathrm{C}(\mathrm{p},\gamma)^{13}\mathrm{N}$, which feeds the cycle, at $t=134.0\ \mathrm{s}$ ($T_9=0.104$); and $^{15}\mathrm{N}(\mathrm{p},\alpha)^{12}\mathrm{C}$, which removes material from the $A=15$ group, at $t=147.2\ \mathrm{s}$ ($T_9=0.055$). The numerical freeze-out time $t_{\mathrm{fo}}=144.5\ \mathrm{s}$ falls inside the interval spanned by these crossings, and close to the last of them, which is the reaction that continues to change the ratio for longest. The same pattern holds for the exponential model, where the three crossings occur at $t=0.14$, $0.23$ and $0.59\ \mathrm{s}$ and $t_{\mathrm{fo}}=0.23\ \mathrm{s}$.

The subsequent beta decays of $^{14}\mathrm{O}$ and $^{15}\mathrm{O}$ redistribute
material within the $A=14$ and $A=15$ groups, respectively, but do not directly change the grouped ratio defined in Eq.~\eqref{eq:ratio}.

The two calculations differ in several respects at once. The maximum temperature of the synthetic S1-like trajectory is approximately $2.1$ times that of the reference exponential model, its density at the temperature maximum is lower, it includes a heating phase, it follows a different temperature--density relation, and it remains above $T_9=0.2$ for approximately $38.4\ \mathrm{s}$ and above $T_9=0.1$ for approximately $64.2\ \mathrm{s}$, whereas the exponential model begins cooling immediately and its temperature decreases by a factor of $e$ every $3\tau=0.6\ \mathrm{s}$. The factor of $4.26$ difference in $R_{15/14}$ therefore cannot be assigned to any single one of these properties based on this comparison alone. The matched calculations of Section~\ref{subsec:matched_controls} separate them.

\begin{figure}
  \centering
  \includegraphics[width=\columnwidth]
  {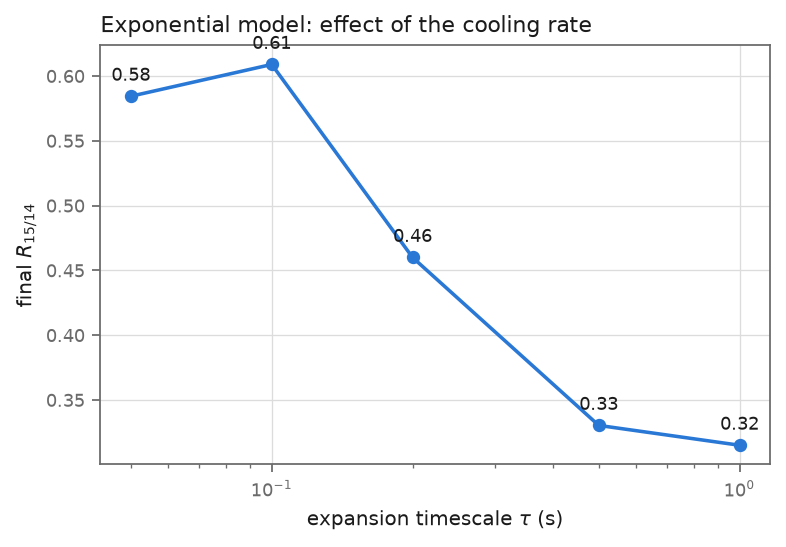}
  \caption{Final value of $R_{15/14}$ obtained with the
    exponential model as a function of the expansion time-scale $\tau$. The dependence is non-monotonic, with the largest ratio occurring near $\tau\simeq0.1\ \mathrm{s}$.}
  \label{fig:tau}
\end{figure}

The importance of the available burning time is further illustrated by varying the expansion time-scale of the exponential model. Figure~\ref{fig:tau} shows that changing $\tau$ from $0.05$ to $1.00\ \mathrm{s}$ moves the final ratio between $0.315$ and $0.609$. The dependence is not monotonic, and the largest value is obtained near $\tau\simeq0.1\ \mathrm{s}$. At the shortest
time-scales, cooling occurs before a substantial abundance of $^{15}\mathrm{O}$ can be produced. At longer time-scales, the material remains at intermediate temperatures for sufficiently long that $^{15}\mathrm{N}(\mathrm{p},\alpha)^{12}\mathrm{C}$ destroys part of the newly formed $A=15$ material.

The full range obtained by varying the exponential expansion time-scale spans approximately a factor of two. This series, however, varies the cooling rate only within the $T_{9,0}=0.20$ exponential family, and therefore cannot by itself establish the relative importance of the different ways in which the two reference histories differ.

\subsection{Matched controls}
\label{subsec:matched_controls}

The reference exponential model and the synthetic S1-like trajectory differ simultaneously in five respects: the temperature maximum, the density at that maximum, the presence or absence of a heating phase, the duration of the high-temperature exposure and the detailed relation between temperature and density. Their factor of $4.26$ difference in $R_{15/14}$ therefore cannot be assigned to any one of them. To separate these contributions, we performed a series of additional exponential calculations in which the initial temperature and density were set to the values reached by the S1-like trajectory at its temperature maximum, $T_{9,0}=0.418$ and $\rho_0=4.00\times10^{3}\ \mathrm{g\,cm^{-3}}$, and only the expansion time-scale was varied. We refer to these below as the {matched exponential series}, to distinguish them both from the reference exponential model, which starts at $T_{9,0}=0.200$, and from the S1-like trajectory itself. Along this series, the temperature and density at the start are fixed by construction, so the duration of the high-temperature exposure is the single free variable. A further calculation raised the peak temperature alone, retaining the reference density and expansion time-scale, so that the step from the reference model is also a single-variable change.

One member of the series is constructed rather than sampled. For the exponential law the time spent above a threshold is $3\tau\ln(T_{9,0}/T_{9,\mathrm{t}})$, so the expansion time-scale that reproduces the S1-like trajectory's own exposure above $T_9=0.2$ can be solved for directly: $\tau=17.35\ \mathrm{s}$, which gives $38.37\ \mathrm{s}$ against the S1-like trajectory's $38.37\ \mathrm{s}$. This matters because the final ratio is not monotonic in exposure. It rises to a maximum near $\tau=2\ \mathrm{s}$ and declines thereafter, so the matched exponential series crosses the S1-like trajectory's final ratio twice, and the member that comes closest in value, $\tau=7\ \mathrm{s}$ with $R^{\mathrm{final}}_{15/14}=1.959$ against the S1-like trajectory's $1.958$, reaches it at less than half the S1-like trajectory's exposure. Comparing at equal exposure rather than at closest value is what the decomposition below requires.

\begin{figure}
  \centering
  \includegraphics[width=\columnwidth]
  {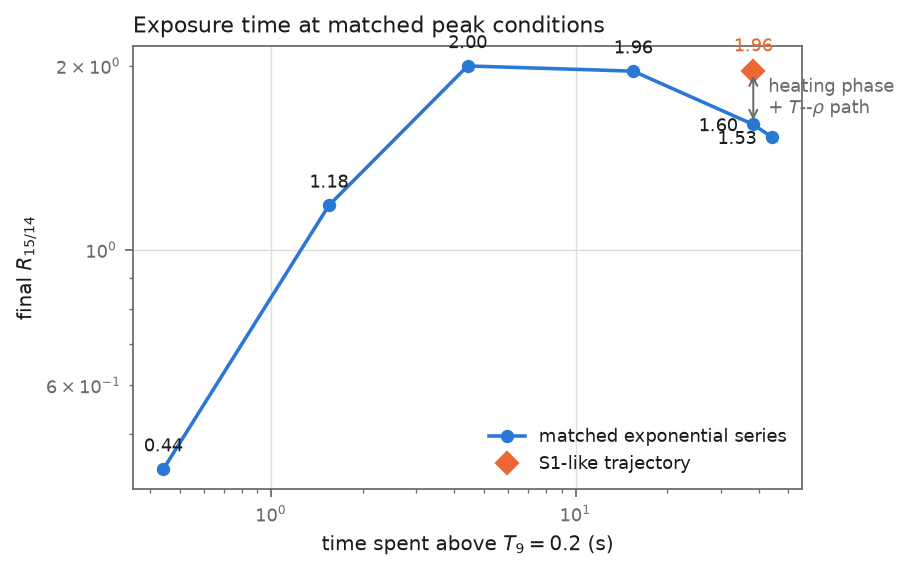}
  \caption{Final $R_{15/14}$ against the time spent above $T_9=0.2$ for the matched exponential series, which shares the S1-like trajectory's temperature maximum and the density at that maximum. The S1-like trajectory result is shown at its own exposure time; the vertical separation is the part that matching the temperature maximum, the density at the temperature maximum and the exposure time does not reproduce.}
  \label{fig:matched}
\end{figure}

The results are listed in Table~\ref{tbl:matched} and shown in Fig.~\ref{fig:matched}. At fixed temperature maximum and density at the temperature maximum, increasing the time spent above $T_9=0.2$ from $0.44$ to $4.42\ \mathrm{s}$ raises the final ratio from $0.437$ to $1.998$. The dependence is again non-monotonic: longer exposures give smaller final ratios, $1.959$ at $15.5\ \mathrm{s}$, $1.603$ at $38.4\ \mathrm{s}$ and $1.527$ at $44.2\ \mathrm{s}$, because $^{15}\mathrm{N}(\mathrm{p},\alpha)^{12}\mathrm{C}$ continues to destroy $A=15$ material once production has ceased.

\begin{table}[width=.9\linewidth,cols=4,pos=h]
\caption{The matched exponential series: exponential models matched to the S1-like trajectory at its temperature maximum, $T_{9,0}=0.418$ and $\rho_0=4.00\times10^{3}\ \mathrm{g\,cm^{-3}}$. The exposure time is the only variable along the series. The row in bold is constructed to reproduce the S1-like trajectory's own exposure above $T_9=0.2$ rather than to bracket it, so that the factorisation of Table~\ref{tbl:decomposition} rests on a computed point. The S1-like trajectory result is repeated for comparison.}
\label{tbl:matched}
\begin{tabular*}{\tblwidth}{@{} LLLL@{} }
\toprule
$\tau$ (s) & $t(T_9>0.2)$ (s) & $R^{\mathrm{final}}_{15/14}$ &
$f_{\mathrm{enh}}$ \\
\midrule
$0.20$  & $0.44$  & $0.437$ & $119$ \\
$0.70$  & $1.55$  & $1.182$ & $321$ \\
$2.00$  & $4.42$  & $1.998$ & $544$ \\
$7.00$  & $15.48$ & $1.959$ & $533$ \\
$\mathbf{17.35}$ & $\mathbf{38.37}$ & $\mathbf{1.603}$ & $\mathbf{436}$ \\
$20.00$ & $44.23$ & $1.527$ & $415$ \\
\midrule
S1-like trajectory & $38.37$ & $1.958$ & $533$ \\
\bottomrule
\end{tabular*}
\end{table}

Along this chosen sequence of matched controls, the difference between the two reference calculations can be factorised into single-variable steps, as shown in Table~\ref{tbl:decomposition}. Raising the temperature from $T_9=0.200$ to $0.418$ at fixed density and expansion time-scale increases the final ratio by a factor of $1.39$. Reducing the density from $1.5\times10^{4}$ to $4.00\times10^{3}\ \mathrm{g\,cm^{-3}}$, as required to match the S1-like trajectory at its temperature maximum, then reduces it by a factor of $0.69$. These two steps very nearly cancel, their product being $0.95$: matching the peak conditions alone leaves the final ratio slightly below that of the reference exponential model. Increasing the exposure from $0.44$ to $38.37\ \mathrm{s}$, which reproduces the S1-like trajectory's exposure exactly, then increases it by a factor of $3.66$. Almost the whole difference between the two histories is carried by this one step and by the residual that follows it.

The individual factors are not a unique causal decomposition, and it is worth being explicit about how far they depend on the order in which the steps are taken. Because the network is non-linear, the two variables interact, and the size of that interaction has been measured directly by carrying out the temperature and density steps in the opposite order. Changing the density first, at the reference temperature, {increases} the final ratio by a factor of $1.30$, and the subsequent temperature change then {decreases} it by a factor of $0.73$. Along the sequence of Table~\ref{tbl:decomposition} the same two changes give $1.39$ and $0.69$. The two orderings necessarily share their combined factor of $0.951$ and their endpoints, but the individual factors differ by about $6\%$ and $13\%$ and, more tellingly, are of opposite sign in the logarithm: whether reducing the density raises or lowers $R_{15/14}$ depends on the temperature at which it is done, and whether raising the temperature does so depends on the density. The factors in Table~\ref{tbl:decomposition} should therefore be read as belonging to that particular sequence of controls, not as independent contributions that could be recombined in any order.

\begin{table*}[width=.9\textwidth,cols=4,pos=t]
\caption{Sequential, order-dependent factorisation of the difference between the reference exponential model and the synthetic S1-like trajectory. The individual factors correspond to the particular sequence of controls listed in the table and should not be interpreted as a unique causal decomposition; taking the first two steps in the opposite order gives $1.30$ and $0.73$ in place of $1.39$ and $0.69$. The final row is the residual that the exponential family cannot reproduce.}
\label{tbl:decomposition}
\begin{tabular*}{\tblwidth}{@{} LLLL@{} }
\toprule
Change & $R$ before & $R$ after & Factor \\
\midrule
Peak temperature, $0.200\rightarrow0.418$ & $0.460$ & $0.638$ & $1.39$ \\
Density at $T_{9,\max}$, $1.5\times10^{4}\rightarrow4.00\times10^{3}$ & $0.638$ & $0.437$ & $0.69$ \\
Exposure, $0.44\rightarrow38.37\ \mathrm{s}$ & $0.437$ & $1.603$ & $3.66$ \\
Heating phase and $T$--$\rho$ path & $1.603$ & $1.958$ & $1.22$ \\
\midrule
Combined & $0.460$ & $1.958$ & $4.26$ \\
\bottomrule
\end{tabular*}
\end{table*}

The member of the matched exponential series that reproduces the S1-like trajectory in temperature at maximum, density at that maximum and exposure time gives $R^{\mathrm{final}}_{15/14}=1.603$, compared with $1.958$ for the S1-like trajectory itself. A residual factor of $1.22$ therefore remains. It must be attributed to the two properties that an exponential prescription cannot reproduce: the heating phase preceding the temperature maximum, during which the composition is already partly processed, and the S1-like trajectory's own temperature--density relation, which differs from the $T_9\propto\rho^{1/3}$ law of Eq.~\eqref{eq:exp_thermo}.

Within the range of histories examined here, the duration of the high-temperature exposure is by far the largest contribution, a factor of $3.66$, exceeding the temperature and density steps under either of the two orderings tested; those two nearly cancel, their product being $0.95$. That conclusion is unaffected by the ordering ambiguity, because the exposure step is taken last in both sequences and is much the largest, while the ambiguity is confined to the two smaller steps, which partly cancel. This factorisation is in any case specific to the two histories compared here and to the exponential family used as a control, and it should not be read as a general partition applicable to arbitrary nova trajectories.

\subsection{Approach to steady flow in the hot CNO cycle}
\label{subsec:steady_flow}

A steady-flow state is approached when, for each intermediate nuclide in the cycle, the rate at which it is produced is balanced by the rate at which it is destroyed. The abundances of the intermediates then change slowly, and the flows through successive links become equal. Testing for this requires every link of the closed cycle. In the beta-limited regime, the two decays are the slow steps, so a comparison restricted to the proton captures cannot show whether the cycle is circulating at a uniform rate. We therefore evaluate the ratios of Eq.~\eqref{eq:flow_ratio} for all six links of the closed cycle of Eq.~\eqref{eq:closed_cycle}, and summarise their agreement at each time by the single quantity
\begin{equation}
  D = \max_j \left| \log_{10} Q_j \right| 
  \label{eq:dispersion}
\end{equation}
the largest deviation of any link from the reference flow. $D=0$ is exact steady flow and $D=\log_{10}2$ means every link lies within a factor of two of the reference. Taking the maximum rather than an average is what makes this a test of the whole cycle: it cannot be made small by a subset of the flows agreeing among themselves.

Two further precautions are needed. Flow ratios are uninformative when the denominator is collapsing, so the analysis is restricted to the interval in which the cycle is actually circulating. The appropriate measure is the throughput, the smallest flow around the loop, since a cycle turns over no faster than its slowest link. We retain the times at which the throughput exceeds one tenth of its own maximum, which for this trajectory gives $77.1\leq t\leq129.0\ \mathrm{s}$, corresponding to $0.132\leq T_9\leq0.418$. The reference flow alone would be a poorer criterion: $^{14}\mathrm{N}(\mathrm{p},\gamma)^{15}\mathrm{O}$ passes through a sharp transient maximum shortly before the temperature peak, while its target is being consumed, and this reflects the emptying of the $^{14}\mathrm{N}$ reservoir rather than circulation.

\begin{figure}
  \centering
  \includegraphics[width=\columnwidth]
  {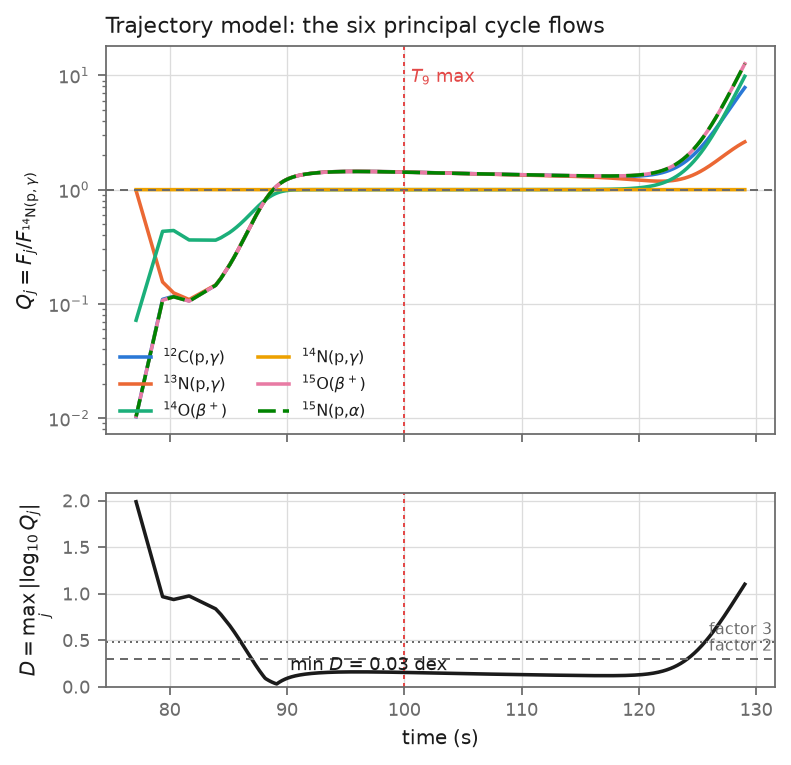}
  \caption{Comparison of the six principal flows of the closed hot-CNO loop along the synthetic S1-like trajectory. The agreement of these flows is necessary but, owing to the side feeding of $^{15}\mathrm{O}$, not sufficient for a steady-flow state. Upper panel: the ratio of each link of the closed cycle of Eq.~\eqref{eq:closed_cycle} to the flow of $^{14}\mathrm{N}(\mathrm{p},\gamma)^{15}\mathrm{O}$. The $^{15}\mathrm{N}(\mathrm{p},\alpha)$ curve is drawn dashed because it lies almost exactly on the $^{15}\mathrm{O}(\beta^+)$ curve. Lower panel: the dispersion of Eq.~\eqref{eq:dispersion}. The time axis is restricted to the interval in which the cycle throughput exceeds one tenth of its maximum, and the temperature maximum is marked.}
  \label{fig:steady}
\end{figure}

Figure~\ref{fig:steady} shows the result. Early in the window, while the material is still heating, the six flows are widely separated: $D$ reaches $1.99$ dex during the transient in $^{14}\mathrm{N}(\mathrm{p},\gamma)^{15}\mathrm{O}$ that accompanies the emptying of the $^{14}\mathrm{N}$ reservoir. The cycle is not circulating uniformly at any of these times.

The convergence that follows is broad. The smallest dispersion is $D=0.031$ dex, that is, all six links agreeing to within $7.3\%$, at $t=89.13\ \mathrm{s}$, where $T_9=0.310$. This is $10.9\ \mathrm{s}$ {before} the temperature maximum at $t=100.01\ \mathrm{s}$, not after it: the six flows come closest together on the rising side of the burning episode. The cycle satisfies $D<\log_{10}1.2$ for $1.46\ \mathrm{s}$, $D<\log_{10}2$, all six links within a factor of two, for $37.2\ \mathrm{s}$ from $t=87.00$ to $124.16\ \mathrm{s}$, and $D<\log_{10}3$ for $39.5\ \mathrm{s}$. These intervals are resolved by the output grid, which has a spacing of $0.042\ \mathrm{s}$ across the burning episode. The six principal links of the closed hot-CNO cycle therefore hold a common flow to within a factor of two over most of the interval in which the cycle circulates at all.

After the material cools, the dispersion grows again, reaching $1.10$ dex by the end of the window, as the proton-capture rates fall at different rates while the beta-decay lifetimes stay fixed. The departure is therefore asymmetric: the cycle enters this condition abruptly, as the proton captures overtake the decays, and leaves it gradually as the material cools.

Whether the agreement of the six links can be read as steady flow of the cycle depends on whether the intermediates are fed and drained by the cycle alone. Table~\ref{tab:nucnetpy_side_flow} gives the side-flow fraction of Eq.~\eqref{eq:side_flow} for each of them, over the $37.2\ \mathrm{s}$ interval in which $D<\log_{10}2$. Five of the six have median fractions between $1.1\times10^{-5}$ and $3.0\times10^{-4}$, and only $^{14}\mathrm{N}$ rises appreciably, to $0.19$ at one point. Those five are fed and drained by the cycle alone throughout.

$^{15}\mathrm{O}$ behaves differently, and its behaviour changes during the interval. Its side-flow fraction begins at $0.92$, falls below $0.5$ at $t=95.05\ \mathrm{s}$ and below $0.1$ at $t=102.06\ \mathrm{s}$, and ends the interval at $7.3\times10^{-4}$; the median over the whole interval is $3.6\times10^{-2}$. The cycle is therefore open at $^{15}\mathrm{O}$ early on and closed at it later, and the crossover occurs shortly after the temperature maximum. Over the final $59.5\%$ of the interval, $f_{\mathrm{side}}(^{15}\mathrm{O})<0.1$.

The channel responsible is the same one in both regimes. At the moment of closest agreement, $t=89.13\ \mathrm{s}$, the reaction $^{18}\mathrm{F}(\mathrm{p},\alpha)^{15}\mathrm{O}$ carries a flow of $4.00\times10^{-5}$, which is $22.5$ times the reference flow of $^{14}\mathrm{N}(\mathrm{p},\gamma)^{15}\mathrm{O}$, $1.78\times10^{-6}$, in the same units. It is fed by the beta decay $^{18}\mathrm{Ne}(\beta^+\nu)^{18}\mathrm{F}$, whose flow is $4.00\times10^{-5}$, along the CNO-II/III path
\begin{equation}
\begin{split}
  ^{16}\mathrm{O}(\mathrm{p},\gamma)\,^{17}\mathrm{F}(\mathrm{p},\gamma)\,
  ^{18}\mathrm{Ne}(\beta^+\nu)\, \\
  ^{18}\mathrm{F}(\mathrm{p},\alpha)\,^{15}\mathrm{O}.
\end{split}
  \label{eq:cno_iii}
\end{equation}
What limits this path is the supply of $^{16}\mathrm{O}$. The initial $^{16}\mathrm{O}$ is consumed during the rise, its mass fraction falling from $5.77\times10^{-3}$ to $6\times10^{-9}$ between $t=70$ and $t=87.5\ \mathrm{s}$, and it is this consumption that builds the $^{18}\mathrm{Ne}$ reservoir. Once the $^{16}\mathrm{O}$ is gone the path cannot be resupplied, the reservoir drains with the $2.4\ \mathrm{s}$ mean lifetime of $^{18}\mathrm{Ne}$, and the side feeding of $^{15}\mathrm{O}$ decays with it. The transition from an open to a closed cycle at $^{15}\mathrm{O}$ is therefore not a change in the reaction network but the exhaustion of a fuel.

\begin{table}[width=.9\linewidth,cols=3,pos=h]
\caption{Side-flow fraction of Eq.~\eqref{eq:side_flow} for each intermediate of the closed hot-CNO cycle, evaluated over the $37.2\ \mathrm{s}$ interval $t=87.00$--$124.16\ \mathrm{s}$ in which all six principal links agree to within a factor of two. The sums run over every reaction in the $68$-nuclide network. Values well below unity mean the nuclide is fed and drained by the cycle alone.}
\label{tab:nucnetpy_side_flow}
\begin{tabular*}{\tblwidth}{@{} LLL@{} }
\toprule
Nuclide & median $f_{\mathrm{side},i}$ & maximum $f_{\mathrm{side},i}$ \\
\midrule
$^{12}\mathrm{C}$  & $3.0\times10^{-4}$ & $1.9\times10^{-3}$ \\
$^{13}\mathrm{N}$  & $1.1\times10^{-5}$ & $6.6\times10^{-4}$ \\
$^{14}\mathrm{O}$  & $2.5\times10^{-5}$ & $5.0\times10^{-3}$ \\
$^{14}\mathrm{N}$  & $2.4\times10^{-4}$ & $1.9\times10^{-1}$ \\
$^{15}\mathrm{O}$  & $3.6\times10^{-2}$ & $9.3\times10^{-1}$ \\
$^{15}\mathrm{N}$  & $6.3\times10^{-5}$ & $1.1\times10^{-4}$ \\
\bottomrule
\end{tabular*}
\end{table}

The consequence is that the closed cycle of Eq.~\eqref{eq:closed_cycle} is not closed at $^{15}\mathrm{O}$ during the first part of the interval, so the agreement of its six links at the moment of closest approach is not by itself evidence that the cycle is circulating in a steady state. It becomes closed there once the $^{18}\mathrm{Ne}$ has decayed. The supported statement is therefore a divided one: the six principal links hold a common flow to within a factor of two for $37.2\ \mathrm{s}$, but only over the later part of that interval, from $t\simeq102\ \mathrm{s}$ onwards, are all six intermediates also fed and drained by the cycle alone. Steady flow in the full sense is approached only in that later portion, after the temperature maximum.

The side feeding is a property of this thermodynamic history rather than of the network. In the exponential model, whose temperature maximum is $T_9=0.200$, the dispersion never falls below $1.35$ dex, so the factor-of-two condition is never met at all; at its closest approach the side-flow fraction of $^{15}\mathrm{O}$ is $1.2\times10^{-3}$. The exponential model begins at its maximum temperature and cools immediately, so it never spends long enough near $T_9\simeq0.2$--$0.3$ to convert its $^{16}\mathrm{O}$ into $^{18}\mathrm{Ne}$, and the CNO-II/III path never becomes important.

The identity of the limiting step is likewise not fixed during the calculation, and the trajectory passes through the transition between the two regimes. The relevant comparison is between the proton-capture time-scale of $^{14}\mathrm{N}$, which falls steeply with temperature, and the beta-decay lifetimes of $^{14}\mathrm{O}$ and $^{15}\mathrm{O}$, which are $101.9$ and $176.0\ \mathrm{s}$ and do not depend on temperature at all.

At the initial conditions of the trajectory, $T_9=0.070$ and $\rho=2.200\times10^{4}\ \mathrm{g\,cm^{-3}}$, the proton-capture time-scale of $^{14}\mathrm{N}$ is $4.8\times10^{3}\ \mathrm{s}$, far longer than either beta lifetime. In this quiescent phase the cycle is limited by $^{14}\mathrm{N}(\mathrm{p},\gamma)^{15}\mathrm{O}$, as in the cold CNO cycle. The proton-capture time-scale falls below the $^{15}\mathrm{O}$ lifetime at $T_9=0.099$, reached at $t=70.4\ \mathrm{s}$, below the $^{14}\mathrm{O}$ lifetime at $T_9=0.111$ and $t=72.6\ \mathrm{s}$, and continues to fall rapidly thereafter. At the temperature maximum, it is $5.7\times10^{-5}\ \mathrm{s}$, shorter than the $^{15}\mathrm{O}$ lifetime by more than six orders of magnitude.

The burning episode therefore takes place in the beta-limited regime, in which the circulation time is governed by beta decays rather than by any proton capture. The abundances confirm this directly. At maximum temperature, $99.7\%$ of the total abundance contained in the hot-CNO species pool resides in the beta-unstable nuclei $^{15}\mathrm{O}$ and $^{14}\mathrm{O}$, in mass fractions $6.50\times10^{-3}$ and $2.47\times10^{-3}$, that is $72.1\%$ and $27.4\%$ of the pool. The pool is
\begin{equation}
\begin{split}
  \mathcal{P} = \{\,
  ^{9\text{--}16}\mathrm{C},\ ^{11\text{--}18}\mathrm{N},\
  ^{12\text{--}21}\mathrm{O}, \\
  ^{14\text{--}23}\mathrm{F},\ ^{16\text{--}19}\mathrm{Ne}
  \,\},
\end{split}
  \label{eq:pool}
\end{equation}
that is, all $40$ carbon, nitrogen, oxygen and fluorine isotopes of the network together with the four neon isotopes that lie on the proton-rich side; it holds a total mass fraction of $9.02\times10^{-3}$ at this time. The heavier neon isotopes $^{20\text{--}25}\mathrm{Ne}$ are excluded because $^{20}\mathrm{Ne}$ is present from the initial composition and takes no part in the burning, so including it would dilute the comparison with material the cycle never touches. The accumulation on $^{15}\mathrm{O}$ and $^{14}\mathrm{O}$ is that expected at a waiting point, and the same $72.5\%$ to $27.5\%$ division holds within the four nuclei of the diagnostic ratio, the two nitrogen isotopes contributing a negligible remainder.

$^{18}\mathrm{Ne}$ acts as a third waiting point, but only transiently and well before the temperature maximum. Its mass fraction peaks at $2.15\times10^{-3}$ at $t=87.5\ \mathrm{s}$, where $T_9=0.286$, holding $22.6\%$ of the pool, and at the moment of closest agreement of the six flows it still holds $18.6\%$. By the temperature maximum it has fallen to $2.38\times10^{-5}$, or $0.3\%$, for the reason given above: the $^{16}\mathrm{O}$ that feeds it has been consumed. The largest reservoir at maximum temperature is therefore $^{15}\mathrm{O}$, and the two-waiting-point picture of the hot CNO cycle applies there, even though a third reservoir dominated the side flows twelve seconds earlier. The classical role of $^{14}\mathrm{N}(\mathrm{p},\gamma)^{15}\mathrm{O}$ as the bottleneck of CNO burning applies to this calculation only during the low-temperature phase that precedes the runaway, and during the corresponding interval after the material has cooled again.

These results show that the final abundance pattern cannot be described by assuming a steady-flow CNO cycle over the complete trajectory. The cycle circulates at all only between $t=77$ and $129\ \mathrm{s}$, it holds a common flow to within a factor of two over most of that window, and it satisfies the stricter requirement that every intermediate be fed by the cycle alone only over the later part of it. Outside that window the individual flows change rapidly in response to the imposed temperature and density history. The interval of near-steady circulation is followed by a non-equilibrium freeze-out, which preserves the resulting imbalance between the $A=14$ and $A=15$ nuclei.

\subsection{Dependence on network size}
\label{subsec:network_dependence}

The trajectory calculation was repeated with the three networks introduced in Section~\ref{subsec:network} to determine whether the predicted CNO isotopic ratio is affected by reactions extending beyond the light-nuclei region. The same thermodynamic trajectory, initial composition and numerical tolerances were used in all three calculations. The only difference between them is therefore the number of nuclides and reactions retained in the network.

\begin{figure}
  \centering
  \includegraphics[width=\columnwidth]
  {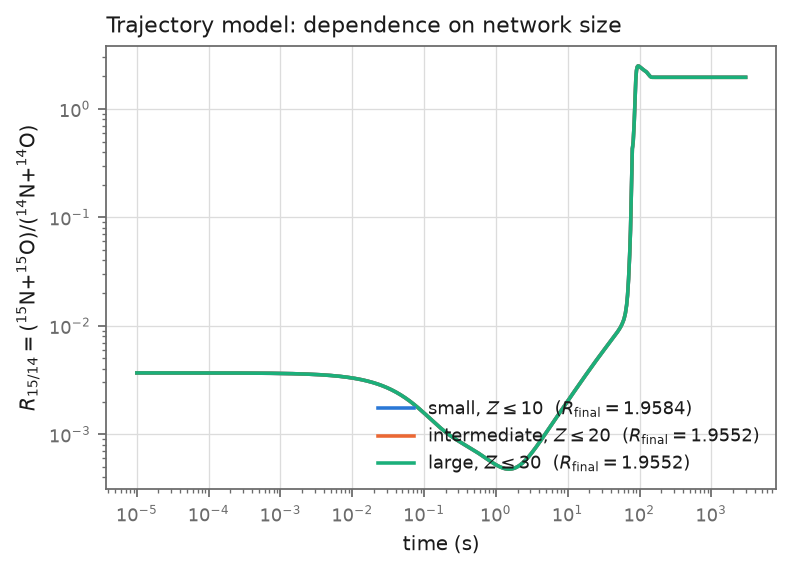}
  \caption{Evolution of $R_{15/14}$ along the synthetic S1-like trajectory for the three nuclear networks. The curves overlap throughout the calculation, and their final values differ by $0.16\,\%$ or less.}
  \label{fig:network}
\end{figure}

The final values of $R_{15/14}$ are listed in Table~\ref{tbl:network}, while their time evolution is shown in Fig.~\ref{fig:network}.

\begin{table*}[width=.9\textwidth,cols=6,pos=t]
\caption{Dependence of the final CNO isotopic ratio on network size for the synthetic S1-like trajectory. The relative difference $\Delta R$ is calculated with respect to the result obtained with the largest network.}
\label{tbl:network}
\begin{tabular*}{\tblwidth}{@{} LLLLLL@{} }
\toprule
Network &
Range &
Nuclides &
Reactions &
$R^{\mathrm{final}}_{15/14}$ &
$\Delta R$ \\
\midrule
Small &
$Z\leq10$ &
$68$ &
$535$ &
$1.958400$ &
$+0.1615\,\%$ \\
Intermediate &
$Z\leq20$ &
$201$ &
$2119$ &
$1.955219$ &
$-0.0012\,\%$ \\
Large &
$Z\leq30$ &
$370$ &
$4172$ &
$1.955242$ &
--- \\
\bottomrule
\end{tabular*}
\end{table*}

The three calculations give nearly identical evolutions of
$R_{15/14}$. Increasing the network from $68$ to $370$ nuclides changes the final ratio from $1.9584$ to $1.9552$, corresponding to a relative difference of approximately $0.16\,\%$. The convergence is not uniform across that range: the two larger networks agree with one another to $0.001\,\%$, so essentially the whole difference lies between $68$ and $201$ nuclides. The cause is not the CNO-II/III path of Section~\ref{subsec:steady_flow}, every member of which has $Z\leq10$ and is therefore present in all three networks, nor is it direct leakage out of the CNO region: the largest reaction flow that leaves the $Z\leq10$ network during the burning episode is smaller than the cycle throughput by six orders of magnitude. It is instead an indirect effect through the hydrogen abundance. The $Z\leq10$ network cannot process $^{20}\mathrm{Ne}$, which has no available proton-capture product within it, so $^{20}\mathrm{Ne}$ survives with a final mass fraction of $1.4\times10^{-3}$ instead of being burnt to $6.3\times10^{-6}$ as it is in the $Z\leq20$ network. The Ne--Na and Mg--Al processing that follows in the larger networks consumes an additional $3.8\times10^{-3}$ in hydrogen mass fraction, $0.53\,\%$ of the total. The truncated network therefore burns at a marginally higher proton abundance, which raises all of the CNO abundances: the $A=15$ group by $0.42\,\%$ and the $A=14$ group by $0.25\,\%$. Because the two groups do not respond equally, their ratio is $0.16\,\%$ higher. The intermediate- and large-network results differ from one another by $0.001\,\%$, which is below the precision at which the ratios are quoted. These differences are much smaller than those produced by changing the thermodynamic history.

The agreement shows that, under the conditions of the adopted nova trajectory, the final $A=15$ to $A=14$ ratio is determined mainly by reactions within and immediately surrounding the CNO region. Extending the calculation through the Ne--Na and Mg--Al regions and towards the iron group does not produce sufficient feedback on the relevant CNO abundances to alter this diagnostic appreciably. The small network is therefore adequate for calculations concerned specifically with the evolution of $R_{15/14}$.

This convergence should not be interpreted as evidence that the larger networks are unnecessary for the complete nucleosynthetic outcome. They contain reaction pathways and nuclides that are absent from the $Z\leq10$ network and consequently provide information on the processing of elements heavier than neon. In the larger-network calculations the processing above neon is extensive, because this trajectory holds the material above $T_9=0.2$ for $38\ \mathrm{s}$. Neon, magnesium, aluminium and silicon are almost entirely consumed, and the material accumulates around calcium, whose mass fraction rises from $6.4\times10^{-5}$ to $4.7\times10^{-3}$, while iron is left essentially unchanged. The contrast with quiescent burning is sharp. In the Sun the neon isotopes survive through every phase of hydrogen and helium burning, with $^{20}\mathrm{Ne}$ and $^{22}\mathrm{Ne}$ remaining dominant throughout \citep{Alkhajeh2026}, and in massive stars aluminium is {produced}, through $\alpha$-, neutron- and proton-capture sequences on $^{22}\mathrm{Ne}$ and $^{23}\mathrm{Na}$ during hydrostatic carbon and neon burning \citep{Abdallah2024}. The nova conditions considered here do the opposite to both, destroying the neon isotopes and the aluminium within a minute. We record this only to indicate the extent of the processing, and do not interpret it further. The accumulation is not an artefact of where the network ends: calcium lies at $Z=20$, well inside the $Z\leq30$ network, the abundance falls away above it, and zinc at the network boundary is not populated at all. It is, however, the product of a single zone of fixed composition burnt without convective mixing for a high-temperature exposure that is itself an analytic assumption, and its convergence with respect to still larger networks has not been tested. It should therefore be read as a property of this calculation and not as a prediction for nova ejecta. The CNO diagnostic that is the subject of this paper is unaffected: it is converged to $0.16\,\%$ across the same range of network sizes.

The processing of these heavier nuclei proceeds through hot hydrogen burning in the Ne--Na and Mg--Al regions and beyond \citep{Iliadis2002}. Although these reactions alter the abundances of nuclei outside the CNO region, their effect on $R_{15/14}$ remains at the $0.2\,\%$ level in the present calculations. The required network size therefore depends on the quantity being studied: the small network is sufficient for the CNO isotopic ratio, whereas the intermediate and large networks are required when the heavier-element yields are of interest. 

\subsection{Elemental CNO abundances}
\label{subsec:elemental_abundances}

In addition to the isotopic ratio $R_{15/14}$, we examine the total mass fractions of carbon, nitrogen and oxygen. For each element, the elemental mass fraction is obtained by summing the mass fractions of all its isotopes included in the network:
\begin{equation}
  X(Z)=\sum_A X(^{A}Z),
  \label{eq:element_mass_fraction}
\end{equation}
where $Z$ denotes the element and $A$ is the mass number. Table~\ref{tbl:elements} gives the final elemental mass fractions obtained with the reference exponential model and the synthetic S1-like trajectory. Both results in this table were calculated with the $Z\leq10$ network.

\begin{table}[pos=t]
\caption{Initial and final elemental mass fractions of carbon, nitrogen and oxygen. The values in parentheses give the final abundance divided by its initial value. The initial values are those actually used by the calculations, that is the solar abundances of Section~\ref{subsec:composition} after the renormalisation that follows removal of species outside the network's charge range, which raises them by $0.32\,\%$ for the $Z\leq10$ network.}
\label{tbl:elements}

\centering
\small
\setlength{\tabcolsep}{4pt}
\renewcommand{\arraystretch}{1.15}

\begin{tabular}{@{}lccc@{}}
\toprule
Element & Initial & Exponential & Trajectory \\
\midrule

C &
$2.31\times10^{-3}$ &
\shortstack{$1.11\times10^{-4}$\\$(0.05)$} &
\shortstack{$5.01\times10^{-4}$\\$(0.22)$} \\

N &
$8.03\times10^{-4}$ &
\shortstack{$2.27\times10^{-3}$\\$(2.8)$} &
\shortstack{$8.36\times10^{-3}$\\$(10.4)$} \\

O &
$5.81\times10^{-3}$ &
\shortstack{$6.78\times10^{-3}$\\$(1.2)$} &
\shortstack{$1.22\times10^{-5}$\\$(2.1\times10^{-3})$} \\

\bottomrule
\end{tabular}
\end{table}

Both thermodynamic histories convert a substantial fraction of the initial carbon into other CNO nuclei. In the exponential model, the final carbon mass fraction is
$1.11\times10^{-4}$, corresponding to approximately $5\%$ of its initial value. The trajectory calculation retains a larger carbon abundance of $5.01\times10^{-4}$, or approximately $22\%$ of the initial value.

Nitrogen is enhanced in both calculations, but the enhancement is considerably stronger for the synthetic S1-like trajectory. The exponential model increases the total nitrogen mass fraction from $8.03\times10^{-4}$ to $2.27\times10^{-3}$, corresponding to an enhancement by a factor of approximately $2.8$. Along the synthetic S1-like trajectory, the final nitrogen mass fraction reaches $8.36\times10^{-3}$, or approximately $10.4$ times its initial value.

The largest difference between the two models occurs in the oxygen abundance. The exponential model increases the total oxygen mass fraction by approximately $17\%$, from $5.81\times10^{-3}$ to $6.78\times10^{-3}$. By contrast, the synthetic S1-like trajectory reduces it to
$1.22\times10^{-5}$, corresponding to a depletion by a factor of approximately $4.8\times10^{2}$. The $^{16}\mathrm{O}$ mass fraction alone decreases from $5.77\times10^{-3}$ to $6.49\times10^{-6}$; the elemental total of $5.79\times10^{-3}$ includes $^{17}\mathrm{O}$ and $^{18}\mathrm{O}$.

The strong oxygen depletion in the trajectory calculation is associated with proton captures on $^{16}\mathrm{O}$, followed by the sequence
\begin{equation}
  ^{16}\mathrm{O}(\mathrm{p},\gamma)^{17}\mathrm{F}
  (\beta^+\nu)^{17}\mathrm{O}
  (\mathrm{p},\alpha)^{14}\mathrm{N}.
  \label{eq:o16_to_n14}
\end{equation}
When the proton-capture time-scale of $^{16}\mathrm{O}$ becomes shorter than the thermodynamic time-scale, material is transferred from oxygen towards nitrogen. The longer high-temperature exposure of the synthetic S1-like trajectory allows this sequence to process most of the initial oxygen before charged-particle reactions freeze out.

The elemental oxygen abundance is less converged with respect to network size than the isotopic ratio considered in Section~\ref{subsec:network_dependence}. With the $Z\leq30$ network, the final oxygen mass fraction in the trajectory calculation is $3.32\times10^{-7}$, approximately a factor of $36.8$ below the value $1.22\times10^{-5}$ obtained with the $Z\leq10$ network. Thus, although extending the network changes $R_{15/14}$ by about $0.16\,\%$, it has a much larger effect on the residual oxygen abundance after the more abundant oxygen isotopes have been strongly depleted.

The two histories therefore produce distinct elemental patterns. The exponential model gives a carbon-poor, nitrogen-enhanced composition while leaving oxygen close to its initial abundance. The hotter and more prolonged trajectory produces a strongly nitrogen-rich composition in which oxygen is almost destroyed. This qualitative pattern resembles the CNO processing found in nova nucleosynthesis calculations \citep{JoseHernanz1998}. The abundances reported here, however, represent the final composition of a single processed zone and should not be interpreted directly as mass-averaged nova ejecta yields.

\section{Discussion}
\label{sec:discussion}

Sensitivity studies of nova nucleosynthesis have overwhelmingly varied the nuclear input while holding the thermodynamic history fixed. \citet{Iliadis2002} varied individual reaction rates within trajectories taken from hydrodynamic models and identified the rates that carry the largest influence on the yields, and subsequent work has refined those rates and their uncertainties \citep{Iliadis2001,Iliadis2010,Sallaska2013}. The present calculations invert that arrangement: the rates, the network and the numerical method are held fixed, and the thermodynamic history is varied under matched controls. The two approaches are complementary, and the comparison here suggests that the history deserves a similar level of systematic treatment.

The most direct point of contact is with the nova thermometers of \citet{Downen2013}, who proposed elemental ratios, N/O among them, as diagnostics of the peak temperature reached in the outburst, and showed that N/O is robust against reaction-rate uncertainties although only weakly dependent on temperature. Our matched controls bear on the implicit assumption in such a calibration, namely that peak temperature is the controlling variable. Raising the temperature maximum from $T_9=0.200$ to $0.418$, together with the accompanying change in density, alters the final N/O ratio by a factor of $2.3$. Holding both of those fixed and varying only the time spent above $T_9=0.2$, from $0.44$ to $15.5\ \mathrm{s}$, alters it by a factor of $3.8\times10^{3}$. A ratio calibrated against peak temperature alone therefore carries an unstated dependence on the shape of the history, and the same caution applies to the grouped isotopic ratio used here, for which the corresponding factors are $1.39$ and $3.66$.

\citet{Denissenkov2014} showed that single-zone calculations driven by maximum-temperature trajectories reproduce the main trends of complete multi-zone models. The residual factor of $1.22$ found in Section~\ref{subsec:matched_controls} quantifies a related but narrower statement: even after the temperature maximum, the density at that maximum and the high-temperature exposure are matched, a simple exponential prescription still fails to reproduce a history that possesses a heating phase and its own temperature--density path. That residual is small compared with the exposure term, which supports the use of simplified histories for trend studies, but it is not negligible if a particular ratio is to be used quantitatively.

The elemental results should not be compared directly with observed ejecta. \citet{JoseHernanz1998} computed yields for a grid of CO and ONe models and reproduced the spectroscopic abundances of several well-studied novae; those yields are averaged over an envelope spanning a range of temperatures and densities. The single zone followed here is, by construction, the most heavily processed material in such an envelope, and its final N/O of $684$, against a solar $0.14$, is correspondingly extreme. The oxygen depletion is also the least converged quantity in the calculation, changing by a factor of $36.8$ between the smallest and largest networks while the grouped isotopic ratio changes by $0.16\,\%$. Ratios formed within a single mass chain are local diagnostics of CNO processing; elemental ratios that straddle the chains are not, and inherit the network truncation as well as the thermodynamic history.

Three limitations bound what these calculations can support. The thermodynamic history is analytic rather than hydrodynamic, so the residual factor above measures the distance between two parameterisations and not the distance from a self-consistent model. The initial composition is solar, whereas nova envelopes are enriched by mixing with the white-dwarf core, which multi-dimensional calculations attribute to Kelvin--Helmholtz instabilities at the core--envelope interface \citep{casanova2011kelvin}; that enrichment changes the flows and, in a self-consistent model, the energy generation that drives the history itself. Electron screening is not included. None of these affects the internal comparison, in which every input other than the thermodynamic history is identical, but each limits the transfer of the absolute abundances to observations \citep{Starrfield2016}.

\section{Conclusions}
\label{sec:conclusions}

We have followed hydrogen burning in a single zone with \textsc{NucNetPy}, JINA ReacLib rates and a solar initial composition, under two thermodynamic histories: an exponential expansion and a synthetic S1-like trajectory whose peak temperature is anchored to model S1 of \citet{Iliadis2002}. With the network, composition and numerical treatment held identical, the diagnostic ratio $R_{15/14}$ rose from $3.68\times10^{-3}$ to $0.460$ in the first case and to $1.958$ in the second, enhancement factors of $125$ and $533$.

Matched controls locate that factor of $4.26$. Pinning the temperature maximum and the density there to the trajectory's values and varying only the exposure gives $1.39$ from the temperature, $0.69$ from the density, $3.66$ from the time spent above $T_9=0.2$, and a residual $1.22$ that no exponential prescription reproduces. The first two nearly cancel and are order-dependent, reversing to $1.30$ and $0.73$, so they are not independent contributions; the exposure term dominates under either ordering tested. The maximum temperature alone therefore does not fix the outcome, which bears directly on diagnostics calibrated against it.

The flow analysis shows that the six principal links of the closed hot-CNO cycle hold a common flow to within a factor of two for $37.2\ \mathrm{s}$, agreeing to $7.3\%$ at their closest, $10.9\ \mathrm{s}$ {before} the temperature maximum. That is not sufficient for steady flow. Five intermediates are fed and drained by the cycle alone, but $^{15}\mathrm{O}$ begins the interval with a side-flow fraction of $0.92$, supplied through $^{18}\mathrm{F}(\mathrm{p},\alpha)^{15}\mathrm{O}$ at $22$ times the reference flow from a transient $^{18}\mathrm{Ne}$ reservoir built out of the initial $^{16}\mathrm{O}$. Once that $^{16}\mathrm{O}$ is exhausted the side feeding stops and the cycle closes, so steady flow is approached only after the temperature maximum, where $99.7\,\%$ of the hot-CNO species pool sits on $^{15}\mathrm{O}$ and $^{14}\mathrm{O}$ in the ratio $72:27$.

Extending the network from $68$ to $370$ nuclides changes $R_{15/14}$ by $0.16\,\%$, so it is a local diagnostic of CNO processing and the small network suffices for it. The elemental abundances are not: the residual oxygen changes by a factor of $36.8$ over the same range, and the two histories move it in opposite directions. Both histories used here are parameterisations, and the zone is the most heavily processed material in an envelope, so these results should not be read as mass-averaged ejecta. Applying the same controls to hydrodynamic CO- and ONe-nova trajectories with mixed compositions would test how far the residual factor and the exposure dependence survive.

\section*{Data and code availability}

The calculations were performed with \textsc{NucNetPy} \citep{nucnetpy}, which is openly available and is applied here for the first time; it derives from \textsc{NucNet Tools} \citep{NucNetTools}. The network archives, the thermodynamic profile, the driver scripts and the full numerical output are available at \url{https://github.com/mtalafha90/Nova_CNO}, together with the verification checks described in the Appendix.

\appendix

\section{Numerical verification}
\label{app:verification}

Every network was checked before use, and the checks are recorded alongside the results. Baryon number is conserved exactly by every reaction in all three networks; the only charge changes are $\pm 1$,  corresponding to beta decays and electron captures, for which ReacLib omits the leptons from the record. No nuclide is a dead end. No rate is non-finite, and no one-body rate exceeds $10^{12}\ \mathrm{s}^{-1}$, anywhere in the temperature range visited. The beta decay rates of $^{13}\mathrm{N}$, $^{14}\mathrm{O}$, $^{15}\mathrm{O}$, $^{17}\mathrm{F}$ and $^{18}\mathrm{F}$ agree with their measured half-lives to within $0.2\,\%$, which tests the fitting function, the coefficients and the units end to end. 

Across all seventeen runs, the solver reported success and reached the end of the integration interval, and the total mass fraction $\sum_i A_i Y_i$ remained equal to unity to within $2 \times 10^{-14}$. The final diagnostic ratio is stable in its sixth significant figure between relative tolerances of $10^{-6}$ and $10^{-8}$.

\printcredits

\bibliographystyle{cas-model2-names}
\bibliography{cas-refs}

\end{document}